\documentclass[
  reprint,
  superscriptaddress,
  amsmath,
  amssymb,
  aps,
  prl
]{revtex4-2}
\usepackage{graphicx}
\usepackage{dcolumn}
\usepackage{bm}
\usepackage{comment}
\usepackage{tikz}
\definecolor{DynamicsBlue}{RGB}{34,79,158}
\usetikzlibrary{arrows.meta}

\newcommand{\WVinline}[2]{%
  \begin{tikzpicture}[
    baseline=-0.5ex,
    x=1pt,y=1pt,
    wire/.style={draw=black,line width=0.35pt},
    index/.style={font=\scriptsize,inner sep=1pt}
  ]
    \path[
      draw=black!55!black,
      fill=#2,
      line width=0.5pt
    ] (0,-11) rectangle (16,11);

    \node[inner sep=0pt,font=\normalsize]
      at (8,0) {$#1$};
\foreach \y/\letter in {11/i,0/j,-11/k} {
  \fill[black] (0,\y) circle[radius=0.8pt];
  \fill[black] (16,\y) circle[radius=0.8pt];
  \node[index,anchor=east]
    at (0,\y) {$\letter_1$};

  \node[index,anchor=west]
    at (16,\y) {$\letter_2$};
}
  \end{tikzpicture}%
}

\begin{document}

\title{Quantum integrability of the family of interaction round-a-face circuits}%

\author{Chiara Paletta}
\email{chiara.paletta@fmf.uni-lj.si}
\affiliation{Department of Physics, Faculty of Mathematics and Physics, University of Ljubljana, Jadranska 19, SI-1000 Ljubljana, Slovenia}
\author{Toma\v z Prosen}
\email{tomaz.prosen@fmf.uni-lj.si}
\affiliation{Department of Physics, Faculty of Mathematics and Physics, University of Ljubljana, Jadranska 19, SI-1000 Ljubljana, Slovenia}
\affiliation{Institute of Mathematics, Physics and Mechanics, Jadranska 19, SI-1000 Ljubljana, Slovenia}

\date{\today}
\begin{abstract}
We construct the integrability structure of the four-parameter deformation of
the Rule~54 quantum cellular automaton in the interaction round-a-face
formalism for periodic and open chains. A star-triangle relation and an
intertwiner prove conservation and commutativity of the transfer matrices,
yielding local conserved charges as well as the inverse evolution and net
soliton current at special spectral points. For open chains with unconditional
boundary flips, an exact similarity transformation maps the dynamics to an
open six-vertex brickwork circuit. Finally, dressing a six-vertex reflection
matrix yields integrable boundaries on an arbitrary even number of sites.
\end{abstract}

\maketitle

\textit{Introduction}---Exactly solved models based on star-triangle
(aka Yang-Baxter) equation represent the main cornerstone of
statistical mechanics in two dimensions (2d) \cite{Baxter,Sierra}. These solutions provide nontrivial mappings from equilibrium physics
in 2d to non-equilibrium (time-dependent) quantum and
stochastic models in 1+1 dimensions. In this way, one relates the
Bethe ansatz for the spectra and 
eigenfunctions of quantum
spin chains and stochastic simple exclusion processes (integrable interacting Markov chains) to integrable vertex models.

On the other hand, interaction-round-a-face (IRF) models of 2d statistical mechanics~\cite{Baxter} have seen considerably less applications in non-equilibrium dynamics of 1+1d quantum systems, even though they are relevant 
for extensively investigated constrained models, such as Rydberg atom chains or related (deformed) PXP models
\cite{DeLeeuw}. IRF models are particularly
suitable for encoding Floquet many-body systems in 
discrete space-time, e.g. discretized 
relativistic field theories, the paradigmatic model being reversible cellular automaton Rule 54~\cite{Bobenko1993,ProsenMejiaMonasterio2016,BucaKlobasProsen2021} and its 4-parametric quantum (or stochastic) deformation~\cite{Prosen2021IRF}.
While deterministic Rule 54 is to date a unique interacting theory with fully solvable (real time) dynamics (dynamical structure factor, multipoint correlations, nonequilibrium quenches, etc)~\cite{BucaKlobasProsen2021}, its
integrability structure has remained 
controversial and unconventional or seemingly complicated despite considerable efforts~\cite{Prosen2021IRF,GomborPozsgay2021,GomborPozsgay2024,PalettaProsen2026}.

In this Letter we resolve this question by presenting elegant star-triangle formulation of integrability of deformed Rule 54 as well as general IRF formulation of multi-particle 
integrable boundaries (via IRF formulation of Sklyanin's~~\cite{Sklyanin1988} double row transfer matrix).
The novelty of our approach lies in the fact that we need two different alternating face tensors, $L(u)$ and $M(u)$, the elements of which (so-called weights) are non-commuting $2\times 2$ matrices. Alternatively, these face tensors depend on four physical corner indices, and two additional auxiliary indices.
The star-triangle relation between these face tensors and the local update face gate proves conservation of the periodic transfer matrix; a
common intertwiner tensor $Q(u,v)$ proves commutativity of the transfer matrices at different spectral parameters.
For open chains, we prove both conservation and mutual commutativity of
double-row transfer matrices for two-site boundary gates that flip the end
spin when its neighbor is occupied and act on it by an arbitrary invertible
$2\times2$ matrix otherwise. 
As an immediate physics result, we derive a commuting hierarchy of conserved charges as well as their boundary corrections.
For unconditional boundary flips and any invertible bulk gate, we construct
an exact similarity transformation mapping the open deformed Rule~54 dynamics
to an open six-vertex brickwork circuit on dual spin chain. Finally, we
construct integrable boundary gates acting on an arbitrary even number of
sites and depending on similar number of free parameters by dressing a six-vertex reflection matrix with the same anisotropy
parameter.

\textit{Periodic boundary conditions}---We first consider a periodic chain of $N$ binary variables
$s_x\in\{0,1\}$, with even $N\geq4$ and site indices understood
modulo $N$. The dynamics consists of local updates of three
consecutive sites: the two neighboring variables $a,c$ remain
unchanged, while the central variable changes from $d$ to $b$
with weight $(f_{ac})_{d}^b$. Following
Ref.~\cite{Prosen2021IRF}, we associate this weight with an
interaction round-a-face (IRF) diagram,
\begin{equation}
 (f_{ac})^{b}_{d}
 =
 \vcenter{\hbox{%
 \begin{tikzpicture}[
   x=11.5bp,y=11.5bp,
   every node/.style={
     font=\small,
     inner sep=1.1pt,
     outer sep=0pt
   }
 ]
   \draw[
     line width=.7pt,
     line join=round
   ]
     (-1,0)--(0,1)--(1,0)--(0,-1)--cycle;

   \node at (0,0) {$f$};
   \node[anchor=east]  at (-1,0) {$a$};
   \node[anchor=south] at (0,1)  {$b$};
   \node[anchor=west]  at (1,0)  {$c$};
   \node[anchor=north] at (0,-1) {$d$};
 \end{tikzpicture}%
 }}.
 \label{eq:bulk-physical-face}
\end{equation}
Time runs upwards: the lower and upper corners carry the
incoming and outgoing central variables, respectively.
Thus $b$ labels the rows and $d$ the columns of the
$2\times2$ matrix $f_{ac}$.

The four matrices specifying deformed Rule~54 are
\begin{equation}
 f_{00}=
 \begin{pmatrix}
  \alpha & \beta\\
  \gamma & \delta
 \end{pmatrix},
 \qquad
 f_{01}=f_{10}=f_{11}=X=
 \begin{pmatrix}
  0 & 1\\
  1 & 0
 \end{pmatrix}.
 \label{eq:bulk-physical-weights}
\end{equation}
Whenever at least one neighbor is occupied, the central
variable flips. The deformation affects only the update
conditioned on two empty neighbors. The deterministic Rule~54
is recovered for $\alpha=\delta=1$ and $\beta=\gamma=0$.
Throughout, we allow the four parameters to be independent
complex numbers with
$\Delta:=\alpha\delta-\beta\gamma\neq0$.
Unitary or column-stochastic choices of $f_{00}$ give
quantum or Markov dynamics, respectively.

One time step of $N$-qubit IRF circuit consists of two staggered layers,
$\mathcal U=\mathcal U_{\rm e}\mathcal U_{\rm o}$, factorizing explicitly as
\begin{equation}
 \mathcal U_{\boldsymbol r,\boldsymbol s}
 =
 \prod_{j=1}^{N/2}
 (f_{r_{2j-1}r_{2j+1}})^{r_{2j}}_{s_{2j}}\,
 (f_{s_{2j}s_{2j+2}})^{r_{2j+1}}_{s_{2j+1}},
 \label{eq:bulk-dynamics-irf}
\end{equation}
where $\boldsymbol s=(s_1,\ldots,s_N)$ and
$\boldsymbol r=(r_1,\ldots,r_N)$ are the initial and final
configurations.

In the IRF representation, the matrix elements of the propagator are partition sums on a tilted square lattice,
\begin{equation}
 \mathcal U_{\boldsymbol r,\boldsymbol s}
 =
 \vcenter{\hbox{%
 \begin{tikzpicture}[
   x=12bp,y=10.5bp,
   every node/.style={font=\scriptsize,inner sep=1pt,outer sep=0pt}
 ]
   \begin{scope}
     \clip (.5,-.03) rectangle (8.5,3.03);
     \foreach \h in {1,2}{
       \foreach \i in {0,...,9}{
         \pgfmathtruncatemacro{\active}{mod(\i+\h,2)}
         \ifnum\active=0
           \draw[black,line width=.65pt,line join=round]
             (\i,{\h-1})--({\i-1},\h)
             --(\i,{\h+1})--({\i+1},\h)--cycle;
         \fi
       }
     }
   \end{scope}

   \foreach \x in {.5,8.5}{
     \draw[black!45,densely dashed,line width=.35pt]
       (\x,-.12)--(\x,3.12);
   }

   \foreach \i/\lab in {1/1,2/2,8/N}{
     \pgfmathtruncatemacro{\dynbase}{1-mod(\i,2)}
     \draw[black!65,line width=.35pt]
       (\i,\dynbase)--(\i,-.55) node[anchor=north] {$s_{\lab}$};
     \draw[black!65,line width=.35pt]
       (\i,{2+\dynbase})--(\i,3.55) node[anchor=south] {$r_{\lab}$};
   }

   \draw[-{Latex[length=2.7pt,width=2pt]},black!75,line width=.45pt]
     (9.15,.35)--(9.15,2.65) node[midway,right=2pt] {$t$};
 \end{tikzpicture}%
 }}.
 \label{eq:bulk-propagator-irf}
\end{equation}
Each face carries the weight of Eq.~\eqref{eq:bulk-physical-face}.
We introduce two face tensors, \(  L\!\begin{smallmatrix}
i_1 & i_2\\
j_1 & j_2\\
k_1 & k_2
\end{smallmatrix}=\WVinline{L}{green!25}
\) and \(  M\!\begin{smallmatrix}
i_1 & i_2\\
j_1 & j_2\\
k_1 & k_2
\end{smallmatrix}=\WVinline{M}{red!25}
\), with four corner (physical) indices and one additional (auxiliary) index on each (vertical) side.
 They satisfy the local IRF (star-triangle) relation
\begin{equation}
\begin{gathered}
\vcenter{\hbox{%
\begin{tikzpicture}[
  x=17pt,y=17pt,
  face/.style={
    draw=black,line width=.6pt,line join=round
  },
  auxline/.style={
    draw=black,densely dashed,line width=.4pt
  },
  every node/.style={text=black,outer sep=0pt},
  tensor/.style={font=\scriptsize,inner sep=0pt},
  height/.style={font=\scriptsize,inner sep=1.3pt}
]
  \path[face,fill=red!25]
    (-1,2.4)--(0,3.4)--(0,2)--(-1,1)--cycle;
  \path[face,fill=green!25]
    (0,3.4)--(1,2.4)--(1,1)--(0,2)--cycle;
  \path[face,fill=white]
    (-1,1)--(0,2)--(1,1)--(0,0)--cycle;

  \draw[auxline] (-1,1.7)--(0,2.7)--(1,1.7);

  \node[tensor] at (-.5,2.1) {$M$};
  \node[tensor] at ( .5,2.1) {$L$};
  \node[tensor] at (0,1) {$f$};

  \fill (0,2.7) circle[radius=.85pt];
  \fill (0,2)   circle[radius=.85pt];
  \node[height,anchor=south] at (0.15,2.7) {$i$};
  \node[height,anchor=north] at (0,1.9)   {$j$};

  \node at (1.95,1.7) {$=$};

  \begin{scope}[shift={(3.9,0)}]
    \path[face,fill=green!25]
      (-1,2.4)--(0,1.4)--(0,0)--(-1,1)--cycle;
    \path[face,fill=red!25]
      (0,1.4)--(1,2.4)--(1,1)--(0,0)--cycle;
    \path[face,fill=white]
      (-1,2.4)--(0,3.4)--(1,2.4)--(0,1.4)--cycle;

    \draw[auxline] (-1,1.7)--(0,.7)--(1,1.7);

    \node[tensor] at (-.5,1.15) {$L$};
    \node[tensor] at ( .5,1.15) {$M$};
    \node[tensor] at (0,2.4) {$f$};

    \fill (0,1.4) circle[radius=.85pt];
    \fill (0,.7)  circle[radius=.85pt];
    \node[height,anchor=south] at (0,1.5) {$i$};
    \node[height,anchor=north] at (0.15,.7)  {$j$};
  \end{scope}

  \foreach \offset in {0,3.9}{
    \begin{scope}[shift={(\offset,0)}]
      \foreach \x/\y/\lab/\anc in {
        -1/2.4/a/east, -1/1.7/b/east, -1/1/c/east,
         0/0/d/north,
         1/1/e/west,    1/1.7/k/west,  1/2.4/g/west,
         0/3.4/h/south%
      }{
        \fill (\x,\y) circle[radius=.85pt];
\node[height,anchor=\anc] at (\x,\y) {$\lab$};
      }
    \end{scope}
  }
  \draw[->,black,line width=.45pt]
    (5.8,.5)--(5.8,2.9) node[height,midway,right=2pt] {$t$};
\end{tikzpicture}%
}}\\[4pt]
 \sum_{i,j=0}^{1}
 M\!\begin{smallmatrix}
   a & h\\ b & i\\ c & j
 \end{smallmatrix}(f_{ce})^{j}_{d}
 L\!\begin{smallmatrix}
   h & g\\ i & k\\ j & e
 \end{smallmatrix}
  =
 \sum_{i,j=0}^{1}
 L\!\begin{smallmatrix}
   a & i\\ b & j\\ c & d
 \end{smallmatrix} (f_{ag})^{h}_{i}
 M\!\begin{smallmatrix}
   i & g\\ j & k\\ d & e
 \end{smallmatrix}.
\end{gathered}
\label{eq:bulk-vwu}
\end{equation}
$L=L(u)$ and $M=M(u)$ depend on a spectral parameter $u$, which we omit for brevity. Their explicit entries are given
in the End Matter. Here (and analogously in subsequent diagrams) the external indices $a,b,c,d,e,k,g,h$ are kept fixed, while interior indices $i,j\in\{0,1\}$ are summed.

$L$ and $M$ are the building blocks of the transfer matrix
\begin{equation}
 \begin{aligned}
  \mathcal T(u)_{\boldsymbol r,\boldsymbol s}
 &=\sum_{\boldsymbol z}\prod_{j=1}^{N/2}
 M(u)\!\begin{smallmatrix}
   r_{2j-1} & r_{2j}\\
   z_{2j-1} & z_{2j}\\
   s_{2j+1} & s_{2j+2}
 \end{smallmatrix}
 \;L(u)\!\begin{smallmatrix}
   r_{2j} & r_{2j+1}\\
   z_{2j} & z_{2j+1}\\
   s_{2j+2} & s_{2j+3}
 \end{smallmatrix}
 \\[5pt]
 &=
\vcenter{\hbox{%
\begin{tikzpicture}[
  x=17pt,y=17pt,
  face/.style={
    draw=black,line width=.6pt,line join=round
  },
  auxline/.style={
    draw=black,densely dashed,line width=.4pt
  },
  wire/.style={
    draw=black!65,line width=.3pt
  },
  every node/.style={text=black,outer sep=0pt},
  tensor/.style={font=\scriptsize,inner sep=0pt},
  height/.style={font=\scriptsize,inner sep=1.3pt}
]
  \foreach \x in {0,...,8}{
    \draw[wire] (\x,-.15)--(\x,2.55);
  }

  \foreach \x in {0,2,4,6}{
    \path[face,fill=red!25]
      (\x,0)--({\x+1},1)
      --({\x+1},2.4)--(\x,1.4)--cycle;

    \path[face,fill=green!25]
      ({\x+1},1)--({\x+2},0)
      --({\x+2},1.4)--({\x+1},2.4)--cycle;
  }

  \draw[auxline]
    (0,.7)--(1,1.7)--(2,.7)--(3,1.7)
    --(4,.7)--(5,1.7)--(6,.7)--(7,1.7)--(8,.7);

  \foreach \x in {0,2,4,6}{
    \node[tensor] at ({\x+.5},1.1) {$M$};
    \node[tensor] at ({\x+1.5},1.1) {$L$};
  }

  \foreach \x in {0,...,8}{
    \fill[black] (\x,{.7+mod(\x,2)})
      circle[radius=.85pt];
  }

  \draw[black!55,densely dashed,line width=.3pt]
    (-.16,-.35)--(-.16,2.6)
    (8.16,-.35)--(8.16,2.6);



  \node[height,anchor=south] at (0,2.83) {$r_{2j-1}$};
  \node[height,anchor=south] at (1,2.83) {$r_{2j}$};

  \node[height,anchor=north] at (0,-.63) {$s_{2j+1}$};
  \node[height,anchor=north] at (1,-.33) {$s_{2j+2}$};

\end{tikzpicture}%
}}
 \end{aligned}
 \label{eq:bulk-transfer-irf}
\end{equation}

Let $\mathcal S$
translate the chain one site to the right, and let
$\mathcal T_1(u)=\mathcal S\mathcal T(u)\mathcal S^{-1}$ denote the
alternate staggering. Repeated use of Eq.~\eqref{eq:bulk-vwu}, with the
periodic identification, gives

\begin{equation}
 \begin{gathered}
 \vcenter{\hbox{%
\begin{tikzpicture}[
  baseline=(current bounding box.center),
  x=11.5bp,y=10.35bp,
  every node/.style={font=\scriptsize,inner sep=1pt,outer sep=0pt},
  wire/.style={draw=black!65,line width=.3pt},
  face/.style={draw=black,line width=.55pt,line join=round},
  middle/.style={draw=black,dash pattern=on 1.1pt off .9pt,line width=.35pt}
]
  \foreach \PanelShift/\RowSign in {0/1,115/-1} {
    \begin{scope}[xshift=\PanelShift bp]
      \ifnum\RowSign=1
        \def\FirstName{M}\def\SecondName{L}
        \def\FirstColor{red!25}\def\SecondColor{green!25}
      \else
        \def\FirstName{L}\def\SecondName{M}
        \def\FirstColor{green!25}\def\SecondColor{red!25}
      \fi

      \foreach \x in {0,...,8}
        \draw[wire] (\x,-1.4)--(\x,3.4);

      \foreach \x in {0,2,4,6} {
        \path[face,fill=\FirstColor]
          (\x,0)--({\x+1},\RowSign)
          --({\x+1},{\RowSign+2})--(\x,2)--cycle;
        \path[face,fill=\SecondColor]
          ({\x+1},\RowSign)--({\x+2},0)
          --({\x+2},2)--({\x+1},{\RowSign+2})--cycle;
      }

      \foreach \c in {1,3,5,7} {
        \path[face,fill=white]
          ({\c-1},{1-\RowSign})--(\c,{2-\RowSign})
          --({\c+1},{1-\RowSign})--(\c,{-\RowSign})--cycle;
        \node at (\c,{1-\RowSign}) {$f$};
      }

      \foreach \x in {0,2,4,6}
        \draw[middle] (\x,1)--({\x+1},{1+\RowSign})
          --({\x+2},1);

      \foreach \x in {0,2,4,6} {
        \node[fill=\FirstColor,inner sep=.35pt]
          at ({\x+.5},{1+.5*\RowSign}) {$\FirstName$};
        \node[fill=\SecondColor,inner sep=.35pt]
          at ({\x+1.5},{1+.5*\RowSign}) {$\SecondName$};
      }

      \foreach \x in {0,...,8}
        \fill[black] (\x,{1+\RowSign*mod(\x,2)})
          circle[radius=.8pt];

      \draw[black!55,densely dashed,line width=.3pt]
        (-.18,-1.1)--(-.18,3.1)
        (8.18,-1.1)--(8.18,3.1);
    \end{scope}
  }

  \node[font=\normalsize,inner sep=0pt] at (9,1) {$=$};
\end{tikzpicture}
 }}
 \\[4pt]
 \begin{aligned}
 \mathcal T(u)\mathcal U_{\rm e}&=\mathcal U_{\rm e}\mathcal T_1(u),\\
 \mathcal T_1(u)\mathcal U_{\rm o}&=\mathcal U_{\rm o}\mathcal T(u).
 \end{aligned}
 \end{gathered}
 \label{eq:bulk-half-trains}
\end{equation}
These two relations imply
\begin{align}
    [\mathcal{T}(u),\mathcal{U}_{\rm e}\mathcal{U}_{\rm o}]=0,
\end{align}
certifying integrability of the deformed Rule 54 circuit.

The local relation~\eqref{eq:bulk-vwu} has the structure of
a scalene Yang--Baxter equation~\cite{Padmanabhan2026Scalene},
which does not, in general, imply mutual commutativity
of the transfer matrices for different spectral parameters.
To exchange two spectral rows, we introduce an
intertwiner $Q(u,v)$ that satisfies
\begin{equation}
\begin{gathered}
\vcenter{\hbox{%
\begin{tikzpicture}[
  baseline=(current bounding box.center),
  x=20bp,y=20bp,
  face/.style={draw=black!55!black,line width=.55pt,line join=round},
  every node/.style={font=\small,inner sep=0pt,outer sep=0pt}
]
  \path[face,fill=orange!25]
    (0,0)--(1,1)--(2,0)--(1,-1)--cycle;
  \path[face,fill=blue!15]
    (1,1)--(2,1)--(3,0)--(2,0)--cycle;
  \path[face,fill=blue!15]
    (2,0)--(3,0)--(2,-1)--(1,-1)--cycle;
  \node at (1,0) {$Q_{u,v}$};
  \node at (2,.5) {$A_u$};
  \node at (2,-.5) {$A_v$};

  \foreach \x in {.5,1.5,2.5} {
    \fill[black] (\x,.5) circle[radius=.7pt];
    \fill[black] (\x,-.5) circle[radius=.7pt];
  }

  \node at (3.75,0) {$=$};

  \begin{scope}[xshift=90bp]
    \path[face,fill=blue!15]
      (0,0)--(1,1)--(2,1)--(1,0)--cycle;
    \path[face,fill=blue!15]
      (0,0)--(1,0)--(2,-1)--(1,-1)--cycle;
    \path[face,fill=orange!25]
      (1,0)--(2,1)--(3,0)--(2,-1)--cycle;
    \node at (1,.5) {$A_v$};
    \node at (1,-.5) {$A_u$};
    \node at (2,0) {$Q_{u,v}$};
    \foreach \x in {.5,1.5,2.5} {
      \fill[black] (\x,.5) circle[radius=.7pt];
      \fill[black] (\x,-.5) circle[radius=.7pt];
    }
  \end{scope}
\end{tikzpicture}%
}}
\end{gathered}
\label{eq:bulk-exchanges}
\end{equation}
where $A_w=A(w)$, $A\in \{L,M\}$ and the crossing $Q_{u,v}$, defined in the End Matter, is the same for both equations.

The crossing is regular and invertible:
$Q(u,u)=1$ and $Q(v,u)Q(u,v)=1$, where multiplication means summing shared indices. Its rational entries are specified in the End Matter. It again satisfies star-triangle relation
\begin{equation}
\begin{gathered}
\vcenter{\hbox{%
\begin{tikzpicture}[
  scale=0.7,
  transform shape,
  x=20bp,y=20bp,
  qface/.style={
    draw=black!55!black,
    fill=orange!25,
    line width=.55pt,
    line join=round
  },
  qweight/.style={
    font=\scriptsize,
    inner sep=0pt,
    outer sep=0pt
  },
  every node/.style={outer sep=0pt}
]
\foreach \Side/\Shift in {0/0,1/5.0}{
  \begin{scope}[shift={(\Shift,0)}]
    \coordinate (a) at (0,2);
    \coordinate (b) at (.8660254,1.5);
    \coordinate (c) at (1.7320508,1);
    \coordinate (d) at (1.7320508,0);
    \coordinate (e) at (1.7320508,-1);
    \coordinate (f) at (.8660254,-1.5);
    \coordinate (g) at (0,-2);
    \coordinate (h) at (-.8660254,-1.5);
    \coordinate (i) at (-1.7320508,-1);
    \coordinate (j) at (-1.7320508,0);
    \coordinate (k) at (-1.7320508,1);
    \coordinate (l) at (-.8660254,1.5);
    \coordinate (q) at (0,0);

    \ifnum\Side=0
      \path[qface] (a)--(c)--(e)--(q)--cycle;
      \path[qface] (q)--(e)--(g)--(i)--cycle;
      \path[qface] (a)--(q)--(i)--(k)--cycle;

      \coordinate (p) at (0,1);
      \coordinate (r) at (.8660254,-.5);
      \coordinate (s) at (-.8660254,-.5);

      \node[qweight] at (.87,.5)   {\large{$Q_{u,v}$}};
      \node[qweight] at (0,-1.0)   {\large{$Q_{u,w}$}};
      \node[qweight] at (-.87,.5)  {\large{$Q_{v,w}$}};
    \else
      \path[qface] (c)--(e)--(g)--(q)--cycle;
      \path[qface] (a)--(c)--(q)--(k)--cycle;
      \path[qface] (k)--(q)--(g)--(i)--cycle;

      \coordinate (p) at (.8660254,.5);
      \coordinate (r) at (0,-1);
      \coordinate (s) at (-.8660254,.5);

      \node[qweight] at (.87,-.5)  {\large{$Q_{v,w}$}};
      \node[qweight] at (0,1.0)    {\large{$Q_{u,w}$}};
      \node[qweight] at (-.87,-.5) {\large{$Q_{u,v}$}};
    \fi

    \foreach \Height in {a,b,c,d,e,f,g,h,i,j,k,l,p,q,r,s}{
      \fill[black] (\Height) circle[radius=1.2pt];
    }
  \end{scope}
}
\node[font=\large,inner sep=0pt] at (2.5,0) {$=$};
\end{tikzpicture}%
}}
\end{gathered}
\label{eq:bulk-qqq}
\end{equation}

Together, Eqs.~\eqref{eq:bulk-vwu},
\eqref{eq:bulk-exchanges} and \eqref{eq:bulk-qqq}
realize the cubic Freidel--Maillet consistency relations
on compatible IRF paths~\cite{FreidelMaillet1991,Hlavaty1997}.

Applying Eq.~\eqref{eq:bulk-exchanges}, we can prove commutativity among transfer matrices for different spectral parameters,

\begingroup
\setlength{\abovedisplayskip}{3pt}
\setlength{\belowdisplayskip}{3pt}
\setlength{\abovedisplayshortskip}{3pt}
\setlength{\belowdisplayshortskip}{3pt}
\begin{gather}
\resizebox{0.92\columnwidth}{!}{%
\begin{tikzpicture}[
  x=16pt,y=16pt,
  face/.style={draw=black,line width=.6pt},
  rail/.style={black!65,line width=.38pt},
  seam/.style={black!70,densely dashed,line width=.5pt},
  cell/.style={font=\scriptsize,inner sep=0pt},
  panel/.style={font=\footnotesize,inner sep=0pt},
  qlabel/.style={font=\small,inner sep=0pt}
]
\newcommand{\VWrows}[1]{%
  \foreach \i in {0,1,2,3}{%
    \pgfmathtruncatemacro{\parity}{mod(\i,2)}%
    \ifnum\parity=0\relax
      \def\facename{M}\def\facecolor{red!25}%
    \else
      \def\facename{L}\def\facecolor{green!26}%
    \fi
    \path[face,fill=\facecolor]
      (\i,0) rectangle ({\i+1},2.5);%
    \draw[rail] (\i,1.25)--({\i+1},1.25);%
    \ifnum#1=0\relax
      \node[cell] at ({\i+.5},1.88) {$\facename_u$};%
      \node[cell] at ({\i+.5},.62) {$\facename_v$};%
    \else
      \node[cell] at ({\i+.5},1.88) {$\facename_v$};%
      \node[cell] at ({\i+.5},.62) {$\facename_u$};%
    \fi
  }%
}
\newcommand{\Rails}[2]{%
  \foreach \yy in {0,.625,1.25,1.875,2.5}{%
    \draw[rail] (#1,\yy)--(#2,\yy);%
  }%
}
\newcommand{\Seams}[2]{%
  \draw[seam] (#1,-.12)--(#1,2.64)
              (#2,-.12)--(#2,2.64);%
}
\newcommand{\Qdiamond}[2]{%
  \path[face,fill=orange!32]
    ({#1-.9},1.25)--(#1,2.5)--({#1+.9},1.25)--(#1,0)--cycle;%
  \node[qlabel] at (#1,1.25) {$#2$};%
}
\begin{scope}[shift={(0,5.0)}]
  \Rails{-.12}{4.12}
  \VWrows{0}
  \Seams{-.12}{4.12}
  \node[panel,anchor=west] at (-.12,3.08) {(a)};
\end{scope}
\node at (4.75,6.25) {$=$};
\begin{scope}[shift={(5.5,5.0)}]
  \Rails{-.08}{8.08}
  \Qdiamond{1.03}{Q_{u,v}}
  \begin{scope}[shift={(2.05,0)}]
    \VWrows{0}
  \end{scope}
  \Qdiamond{7.03}{Q^{-1}_{u,v}}
  \Seams{-.08}{8.08}
  \node[panel,anchor=west] at (-.08,3.08) {(b)};
  \draw[-{Latex[length=2.5pt,width=2pt]},line width=.5pt]
    (1.55,-.60)--(7.55,-.60);
\end{scope}
\node at (-.75,1.25) {$=$};
\begin{scope}[shift={(0,0)}]
  \Rails{-.12}{8.27}
  \VWrows{1}
  \Qdiamond{5.05}{Q_{u,v}}
  \Qdiamond{6.85}{Q^{-1}_{u,v}}
  \Seams{-.12}{8.27}
  \node[panel,anchor=west] at (-.12,3.08) {(c)};
\end{scope}
\node at (8.85,1.25) {$=$};
\begin{scope}[shift={(9.52,0)}]
  \Rails{-.12}{4.12}
  \VWrows{1}
  \Seams{-.12}{4.12}
  \node[panel,anchor=west] at (-.12,3.08) {(d)};
\end{scope}
\end{tikzpicture}%
}
\notag\\[-1ex]
[\mathcal T(u),\mathcal T(v)]=0.
\label{eq:bulk-commuting-family}
\end{gather}
\endgroup
Note:
$M(0)\!\begin{smallmatrix}
   a & d\\
   b & e\\
   c & f
 \end{smallmatrix}=\delta_{db}\delta_{ec}$, while 
$L(0)\!\begin{smallmatrix}
   a & d\\
   b & e\\
   c & f
 \end{smallmatrix}=(f_{ae}^{-1})^{d}_{b}(f_{bf}^{-1})^{e}_{c}$. Closing the row leaves one inverse period, $\mathcal T(0)=\mathcal U^{-1}$.  
The logarithmic derivatives
\begin{equation}
 \mathcal Q_n=\left.\partial_u^n\log\mathcal T(u)\right|_{u=0}
\end{equation}
define a commuting hierarchy of local conserved charges,
\begin{equation}
 [\mathcal Q_n,\mathcal Q_m]=0,
 \qquad
 [\mathcal Q_n,\mathcal U]=0.
\end{equation}

The first charge has a simple local expression in terms of $L$ and $M$. For even $N\geq6$,
\begin{equation}
 \mathcal Q_1
 =\left.\partial_u\mathcal T(u)\right|_{u=0}
   \mathcal T(0)^{-1}
 =\sum_{j=1}^{N/2}q_{2j-1:2j+4},
 \label{eq:bulk-charge-one}
\end{equation}
where
\begin{equation}
 q_{i:i+5}
 =
 U_{i+3}^{-1}
 \left[
   \left.\partial_u \big( L_{i+1}M_i\big)\right|_{u=0}
   U_{i+2}U_{i+1}
 \right]
 U_{i+3},
 \label{eq:bulk-charge-density}
\end{equation}
here $U_i$ denotes the three-site update acting nontrivially on sites $i,i+1,i+2$, with nonzero matrix elements
$\langle abc|U_i|adc\rangle=(f_{ac})_{d}^b$,
while $A_i(u)$, $A=L,M$, acts on sites $i,\ldots,i+3$ with nonzero matrix elements
$\langle abcd|A_i(u)|aefd\rangle = A(u)\!\begin{smallmatrix}a&b\\e&c\\f&d\end{smallmatrix}$.

Up to an overall normalization, a scalar shift, and a
multiple of the net soliton current $\mathcal J$ defined
below, $\mathcal Q_1$ reproduces the range-six conserved
charge $Q_6$ of Ref.~\cite{PalettaProsen2026}. Similarly, the second and third logarithmic
derivatives of the transfer matrix reproduce the
conserved charges $Q_{10}$ and $Q_{14}$, respectively \footnote{A second hierarchy of conserved charges is obtained by spatially reflecting the transfer matrix, replacing $L,M$ with $\overline M,\overline L$ defined below Eq. \eqref{eq:ob-left-b}.}. 

The net soliton current
$\mathcal J=\sum_{j=1}^{N/2}(n_{2j-1}n_{2j}-n_{2j}n_{2j+1})$ (with $n_j=|1\rangle\langle 1|_j$)
can also be recovered directly from the transfer
matrix \footnote{At $u=1$, $L$ and $M$
reduce, up to an auxiliary gauge transformation and
normalization, to products of the scalar IRF tensor of
Ref.~\cite{Prosen2021IRF}.}:
\begin{equation}
 \mathcal T(1)\mathcal T(0)
 =(\beta\gamma)^{-N/2}\lambda^{\mathcal J},
 \qquad \lambda=\frac{\beta(\alpha\delta-\beta\gamma^2)}{\Delta},
 \label{eq:bulk-soliton-current}
\end{equation}
for generic parameters ($\beta\gamma\Delta\lambda\ne 0$, $|\lambda|\ne 1$).

At $\alpha=\delta=1$,
$\beta=\gamma=0$, the relation~\eqref{eq:bulk-vwu} remains valid.
The sum of $\mathcal Q_1$ and its one-site translate
reproduces the homogeneous six-site charge of
Refs.~\cite{FriedmanGopalakrishnanVasseur2019,GomborPozsgay2024}, up to a scalar and a conserved diagonal four-site term, \footnote{Specifically,
$\mathcal Q_1+\mathcal S\mathcal Q_1\mathcal S^{-1}=2N+H(\Delta_{\rm GP}=1)$,
where $H(\Delta_{\rm GP})=\sum_{j=1}^N[q^6(j)-\Delta_{\rm GP}(q^6(j))^2]$
is the one-parameter integrable family of Ref.~\cite{GomborPozsgay2024},
with $\Delta_{\rm GP}=0$ giving the charge of
Ref.~\cite{FriedmanGopalakrishnanVasseur2019} and
$\sum_{j=1}^N(q^6(j))^2$ reducing to a conserved diagonal four-site operator.}.

\colorlet{RFOW}{red!25}
\colorlet{RFOV}{green!25}
\colorlet{RFOK}{violet!15}
\colorlet{RFOAux}{black!70!black}
\newcommand{\RFOTextScale}{1}
\tikzset{
 rfo face/.style={draw=black,line width=.55pt,line join=round},
 rfo wire/.style={draw=black!55,line width=.28pt},
 rfo op/.style={font=\scriptsize,inner sep=.3pt,outer sep=0pt},
 rfo height/.style={font=\scriptsize,inner sep=1pt,outer sep=0pt},
 rfo dot/.style={circle,fill=black,draw=none,inner sep=0pt,minimum size=1.9pt},
 rfo aux/.style={circle,fill=RFOAux,draw=none,inner sep=0pt,minimum size=2.4pt}
}
\newcommand{\RFOPoly}[4]{%
 \path[rfo face,fill=#1] #2 --cycle;
 \node[rfo op] at #3 {\scalebox{\RFOTextScale}{$#4$}};}
\newcommand{\RFODots}[1]{%
 \foreach \rfoPoint in {#1} \node[rfo dot] at \rfoPoint {};}
\newcommand{\RFOAuxDots}[1]{%
 \foreach \rfoPoint in {#1} \node[rfo aux] at \rfoPoint {};}



\newcommand{\RFOEvenAt}[1]{%
 \foreach \rfoJ in {1,3,5}{
  \RFOPoly{white}{({\rfoJ-1},#1)--(\rfoJ,{#1-1})--({\rfoJ+1},#1)--(\rfoJ,{#1+1})}{(\rfoJ,#1)}{f}
 }
 \RFOPoly{white}{(7,{#1-1})--(6,#1)--(7,{#1+1})}{(6.59,#1)}{\tilde{B}}}
\newcommand{\RFOOddAt}[1]{%
 \RFOPoly{white}{(0,{#1-1})--(1,#1)--(0,{#1+1})}{(.41,#1)}{B}
 \foreach \rfoJ in {2,4,6}{
  \RFOPoly{white}{({\rfoJ-1},#1)--(\rfoJ,{#1-1})--({\rfoJ+1},#1)--(\rfoJ,{#1+1})}{(\rfoJ,#1)}{f}
 }}

\newcommand{\RFORowAt}[2]{%
 \pgfmathtruncatemacro{\rfoPhase}{#1}
 \pgfmathtruncatemacro{\rfoLeft}{mod(1+\rfoPhase,2)}
 \pgfmathtruncatemacro{\rfoInner}{mod(2+\rfoPhase,2)}
 \ifnum\rfoPhase=0
  \def\rfoKL{C}\def\rfoKR{\widetilde{C}}
 \else
  \def\rfoKL{C'}\def\rfoKR{\widetilde{C}'}
 \fi
 \RFOPoly{RFOK}{(0,{#2+\rfoLeft})--(1,{#2+\rfoInner})--(1,{#2+\rfoInner+4})--(0,{#2+\rfoLeft+4})}{(.5,{#2+2.5})}{\rfoKL}
 \foreach \rfoJ in {1,...,5}{
  \pgfmathtruncatemacro{\rfoTop}{mod(\rfoJ+1+\rfoPhase,2)}
  \pgfmathtruncatemacro{\rfoNext}{mod(\rfoJ+2+\rfoPhase,2)}
  \pgfmathtruncatemacro{\rfoType}{mod(\rfoJ+\rfoPhase,2)}
  \ifnum\rfoType=1
   \def\rfoUC{RFOV}\def\rfoLC{RFOW}\def\rfoUL{L}\def\rfoLL{\overline M}
  \else
   \def\rfoUC{RFOW}\def\rfoLC{RFOV}\def\rfoUL{M}\def\rfoLL{\overline L}
  \fi
  \RFOPoly{\rfoUC}{(\rfoJ,{#2+\rfoTop})--({\rfoJ+1},{#2+\rfoNext})--({\rfoJ+1},{#2+\rfoNext+2})--(\rfoJ,{#2+\rfoTop+2})}{({\rfoJ+.5},{#2+1.5})}{\rfoUL}
  \RFOPoly{\rfoLC}{(\rfoJ,{#2+\rfoTop+2})--({\rfoJ+1},{#2+\rfoNext+2})--({\rfoJ+1},{#2+\rfoNext+4})--(\rfoJ,{#2+\rfoTop+4})}{({\rfoJ+.5},{#2+3.5})}{\rfoLL}
 }
 \RFOPoly{RFOK}{(6,{#2+\rfoLeft})--(7,{#2+\rfoInner})--(7,{#2+\rfoInner+4})--(6,{#2+\rfoLeft+4})}{(6.5,{#2+2.5})}{\rfoKR}
 \foreach \rfoX in {1,...,6}{
  \pgfmathtruncatemacro{\rfoTop}{mod(\rfoX+1+\rfoPhase,2)}
  \foreach \rfoDY in {0,2,4}\node[rfo dot]at(\rfoX,{#2+\rfoTop+\rfoDY}){};
  \foreach \rfoDY in {1,3}\node[rfo aux]at(\rfoX,{#2+\rfoTop+\rfoDY}){};
 }
 \RFODots{(0,{#2+\rfoLeft}),(0,{#2+\rfoLeft+4}),(7,{#2+\rfoInner}),(7,{#2+\rfoInner+4})}
}
\newcommand{\RFOTransfer}{%
\begin{tikzpicture}[x=19pt,y=-9pt,
 rfo dot/.append style={minimum size=1.0pt},
 rfo aux/.append style={fill=black,minimum size=1.4pt}]
 \foreach \rfoX in {0,...,7}\draw[rfo wire](\rfoX,-.55)--(\rfoX,5.55);
 \RFORowAt{0}{0}
\end{tikzpicture}}

\newcommand{\RFOTrain}{%
\begin{tikzpicture}[x=9.3pt,y=-6.2pt,
 rfo op/.append style={inner sep=.1pt},
 rfo dot/.append style={minimum size=1.25pt},
 rfo aux/.append style={minimum size=1.65pt}]
 \def\RFOTextScale{.80}
 \foreach \rfoStage in {0,1,2}{
  \begin{scope}[shift={({8.4*\rfoStage},0)}]
   \foreach \rfoX in {0,...,7}\draw[rfo wire](\rfoX,-.4)--(\rfoX,7.4);
   \ifnum\rfoStage=0
    \RFORowAt{0}{2}\RFOOddAt{2}\RFOEvenAt{1}
    \node[rfo op]at(3.5,8.5){$\mathcal U\mathcal T$};
   \fi
   \ifnum\rfoStage=1
    \RFORowAt{1}{1}\RFOOddAt{6}\RFOEvenAt{1}
    \node[rfo op]at(3.5,8.5){$\mathcal U_{\rm e}\mathcal T_1\mathcal U_{\rm o}$};
   \fi
   \ifnum\rfoStage=2
    \RFORowAt{0}{0}\RFOOddAt{6}\RFOEvenAt{5}
    \node[rfo op]at(3.5,8.5){$\mathcal T\mathcal U$};
   \fi
  \end{scope}
 }
 \node[rfo op]at(7.7,3.5){$=$};
 \node[rfo op]at(16.1,3.5){$=$};
\end{tikzpicture}}

\begingroup
\colorlet{RFIW}{red!25}
\colorlet{RFIV}{green!25}
\colorlet{RFIK}{violet!15}
\colorlet{RFIAux}{black}
\newcommand{\RFITextScale}{1}
\tikzset{
 rfi face/.style={draw=black,line width=.55pt,line join=round},
 rfi wire/.style={draw=black!55,line width=.28pt},
 rfi op/.style={font=\scriptsize,inner sep=.3pt,outer sep=0pt},
 rfi height/.style={font=\scriptsize,inner sep=1pt,outer sep=0pt},
 rfi dot/.style={circle,fill=black,draw=none,inner sep=0pt,minimum size=1.9pt},
 rfi aux/.style={circle,fill=RFIAux,draw=none,inner sep=0pt,minimum size=2.4pt}
}
\newcommand{\RFIPoly}[4]{%
 \path[rfi face,fill=#1] #2 --cycle;
 \node[rfi op] at #3 {$#4$};}
\newcommand{\RFIDots}[1]{%
 \foreach \rfiPoint in {#1} \node[rfi dot] at \rfiPoint {};}
\newcommand{\RFIAuxDots}[1]{%
 \foreach \rfiPoint in {#1} \node[rfi aux] at \rfiPoint {};}

\newcommand{\RFIBoundaryB}[1]{%
\ifnum#1=0
\def\rfiBx{9.8pt}\def\rfiBy{-7pt}
\def\rfiBShift{4.4}\def\rfiBEq{3.6}
\else
\def\rfiBx{14pt}\def\rfiBy{-7.5pt}
\def\rfiBShift{6.3}\def\rfiBEq{4.55}
\fi
\begin{tikzpicture}[x=\rfiBx,y=\rfiBy]
 \ifnum#1=0
  \tikzset{
 rfi face/.append style={line width=.385pt},
 rfi op/.append style={font=\scriptsize,inner sep=.3pt},
 rfi dot/.append style={minimum size=1.61pt},
 rfi aux/.append style={minimum size=1.4pt}
}
  \def\rfiFirst{C}\def\rfiSecond{C'}\def\rfiGate{B}
 \else
  \def\rfiFirst{\widetilde C'}\def\rfiSecond{\widetilde C}\def\rfiGate{\tilde{B}}
 \fi
 \foreach \rfiPanel in {0,1}{
  \begin{scope}[shift={({\rfiBShift*\rfiPanel},0)}]
   \ifnum#1=1 \begin{scope}[shift={(2.8,0)},xscale=-1]\fi
   \ifnum\rfiPanel=0
    \RFIPoly{RFIK}{(0,2)--(2.8,1)--(2.8,5)--(0,6)}{(1.2,3.55)}{\rfiFirst}
    \RFIPoly{white}{(0,0)--(2.8,1)--(0,2)}{(.9,1)}{\rfiGate}
    \RFIDots{(0,0),(0,2),(0,6),(2.8,1),(2.8,3),(2.8,5)}
   \else
    \RFIPoly{RFIK}{(0,0)--(2.8,1)--(2.8,5)--(0,4)}{(1.2,2.45)}{\rfiSecond}
    \RFIPoly{white}{(0,4)--(2.8,5)--(0,6)}{(.9,5)}{\rfiGate}
    \RFIDots{(0,0),(0,4),(0,6),(2.8,1),(2.8,3),(2.8,5)}
   \fi
   \RFIAuxDots{(2.8,2),(2.8,4)}
   \ifnum#1=1 \end{scope}\fi
  \end{scope}
 }
 \node[font=\scriptsize] at (\rfiBEq,3) {$=$};
\end{tikzpicture}}

\newcommand{\RFIBoundaryC}[1]{%
\ifnum#1=0
  \def\rfiCx{12.74pt}\def\rfiCy{-7.35pt}
  \def\rfiCShift{5.3}\def\rfiCEq{4.65}
\else
  \def\rfiCx{18.2pt}\def\rfiCy{-8.4pt}
  \def\rfiCShift{6.4}\def\rfiCEq{5.2}
\fi
\begin{tikzpicture}[x=\rfiCx,y=\rfiCy]
 \ifnum#1=0
\tikzset{
 rfi face/.append style={line width=.385pt},
 rfi op/.append style={font=\scriptsize,inner sep=.3pt},
 rfi dot/.append style={minimum size=1.61pt},
 rfi aux/.append style={minimum size=1.4pt}
}
  \def\rfiFirst{C'}\def\rfiSecond{C}
  \def\rfiA{M}\def\rfiB{L}\def\rfiAC{RFIW}\def\rfiBC{RFIV}
 \else
  \def\rfiFirst{\tilde K}\def\rfiSecond{\tilde K'}
  \def\rfiA{L}\def\rfiB{M}\def\rfiAC{RFIV}\def\rfiBC{RFIW}
 \fi
 \foreach \rfiPanel in {0,1}{
  \begin{scope}[shift={({\rfiCShift*\rfiPanel},0)}]
   \ifnum#1=1 \begin{scope}[shift={(4,0)},xscale=-1]\fi
   \ifnum\rfiPanel=0
    \RFIPoly{RFIK}{(0,1)--(2,2)--(2,6)--(0,5)}{(.82,3.25)}{\rfiFirst}
    \RFIPoly{\rfiAC}{(2,2)--(4,1)--(4,3)--(2,4)}{(3,2.5)}{\rfiA}
    \RFIPoly{\rfiBC}{(2,4)--(4,3)--(4,5)--(2,6)}{(3,4.5)}{\overline{\rfiB}}
    \RFIPoly{white}{(0,1)--(2,0)--(4,1)--(2,2)}{(2,1)}{f}
    \RFIAuxDots{(2,3),(2,5),(4,2),(4,4)}
   \else
    \RFIPoly{RFIK}{(0,1)--(2,0)--(2,4)--(0,5)}{(.82,2.75)}{\rfiSecond}
    \RFIPoly{\rfiBC}{(2,0)--(4,1)--(4,3)--(2,2)}{(3,1.5)}{\rfiB}
    \RFIPoly{\rfiAC}{(2,2)--(4,3)--(4,5)--(2,4)}{(3,3.5)}{\overline{\rfiA}}
    \RFIPoly{white}{(0,5)--(2,4)--(4,5)--(2,6)}{(2,5)}{f}
    \RFIAuxDots{(2,1),(2,3),(4,2),(4,4)}
   \fi
   \RFIDots{(0,1),(0,5),(2,0),(2,2),(2,4),(2,6),(4,1),(4,3),(4,5)}
   \ifnum#1=1 \end{scope}\fi
  \end{scope}
 }
 \node[font=\scriptsize] at (\rfiCEq,3) {$=$};
\end{tikzpicture}}

\textit{Open boundary conditions}---Consider an open chain of $N=2m\geq4$ spins. At its ends, we apply
the two-site control gates
\begin{equation}
\begin{aligned}
 (B_a)^{b}_{d}
 & = \vcenter{\hbox{%
   \begin{tikzpicture}[x=13bp,y=11bp,
     every node/.style={font=\scriptsize,inner sep=1pt}]
     \draw[line width=.75pt,line join=round]
       (0,-1)--(1,0)--(0,1)--cycle;
     \node at (.34,0) {$B$};
     \node[anchor=north] at (0,-1) {$d$};
     \node[anchor=south] at (0,1)  {$b$};
     \node[anchor=west]  at (1,0)  {$a$};
   \end{tikzpicture}}},\qquad
 (\tilde B_a)^{b}_{d}
 = \vcenter{\hbox{%
   \begin{tikzpicture}[x=13bp,y=11bp,
     every node/.style={font=\scriptsize,inner sep=1pt}]
     \draw[line width=.75pt,line join=round]
       (1,-1)--(0,0)--(1,1)--cycle;
     \node at (.66,0) {$\tilde B$};
     \node[anchor=north] at (1,-1) {$d$};
     \node[anchor=south] at (1,1)  {$b$};
     \node[anchor=east]  at (0,0)  {$a$};
   \end{tikzpicture}}}.
\end{aligned}
\label{eq:open-boundary-half-faces}
\end{equation}
Here $B_0=\bigl(\begin{smallmatrix}
 b_{00} & b_{01}\\
 b_{10} & b_{11}
\end{smallmatrix}\bigr)$, $\tilde B_0=\bigl(\begin{smallmatrix}
 \tilde b_{00} & \tilde b_{01}\\
 \tilde b_{10} & \tilde b_{11}
\end{smallmatrix}\bigr)$, and $B_1=\tilde B_1=X$. $B_0$ and $\tilde{B}_0$ are chosen independently and have nonzero determinants.

One time step consists of two staggered layers,
$\mathcal U=\mathcal U_{\rm e}\mathcal U_{\rm o}$, and factorizes as
\begin{equation}
\begin{aligned}
 \mathcal U_{\boldsymbol r,\boldsymbol s}
 &= (B_{s_2})^{r_1}_{s_1}
 (\tilde{B}_{r_{N-1}})^{r_N}_{s_N}\\
 &\quad\times\prod_{j=1}^{m-1}
 (f_{r_{2j-1}r_{2j+1}})^{r_{2j}}_{s_{2j}}\,
(f_{s_{2j}s_{2j+2}})^{r_{2j+1}}_{s_{2j+1}},
\end{aligned}
\label{eq:open-dynamics-weights}
\end{equation}
and in the diagrammatic IRF representation,
\begin{equation}
 \mathcal U_{\boldsymbol r,\boldsymbol s}
 =
 \vcenter{\hbox{%
 \begin{tikzpicture}[
   x=12bp,y=10.5bp,
   every node/.style={font=\scriptsize,inner sep=1pt,outer sep=0pt},
   face/.style={draw=black,line width=.65pt,line join=round}
 ]
   \foreach \h in {1,2}{
     \foreach \i in {2,...,7}{
       \pgfmathtruncatemacro{\active}{mod(\i+\h,2)}
       \ifnum\active=0
         \draw[face]
           (\i,{\h-1})--({\i-1},\h)
           --(\i,{\h+1})--({\i+1},\h)--cycle;
       \fi
     }
   }

   \draw[face] (1,0)--(2,1)--(1,2)--cycle;
   \draw[face] (8,1)--(7,2)--(8,3)--cycle;

   \foreach \i/\lab in {1/1,2/2,8/N}{
     \pgfmathtruncatemacro{\dynbase}{1-mod(\i,2)}
     \draw[black!65,line width=.35pt]
       (\i,\dynbase)--(\i,-.55) node[anchor=north] {$s_{\lab}$};
     \draw[black!65,line width=.35pt]
       (\i,{2+\dynbase})--(\i,3.55) node[anchor=south] {$r_{\lab}$};
   }

   \draw[-{Latex[length=2.7pt,width=2pt]},black!75,line width=.45pt]
     (9.15,.35)--(9.15,2.65) node[midway,right=2pt] {$t$};
 \end{tikzpicture}%
 }}
 \label{eq:open-dynamics-irf}
\end{equation}
Each bulk face carries the weight of 
Eq.~\eqref{eq:bulk-physical-face}, while the boundary triangular faces
carry the corresponding weights in Eq. \eqref{eq:open-boundary-half-faces}.

We introduce boundary cap tensors $C(u)$ and ${C}'(u)$, depending on five physical and two alternating auxiliary indices at interior side. Explicit expressions are provided in the End Matter.
They satisfy two local relations,
\begin{equation}
 \vcenter{\hbox{\RFIBoundaryB{0}}}\,
 \hspace{3pt}
 \vcenter{\hbox{\RFIBoundaryC{0}}}
 \label{eq:ob-left-b}
\end{equation}
where 
$
 \overline A(u)\!\begin{smallmatrix}a&b\\\xi&\eta\\c&d\end{smallmatrix}
=A(u) \!\begin{smallmatrix}b&a\\\eta&\xi\\d&c\end{smallmatrix}.
$

\endgroup

At the right end, we introduce analogous tensors
$\widetilde C(u)$ and $ \widetilde C'(u)$, satisfying the corresponding right boundary
relations following from Eqs.~\eqref{eq:ob-left-b} by spatial
reflection, with the two staggered cuts exchanged
and the auxiliary orientation reversed.

The transfer matrix is the double row
\begin{equation}
 \mathcal T(u)_{\boldsymbol r,\boldsymbol s}
 =\vcenter{\hbox{\RFOTransfer}}
 \label{eq:ob-transfer}
\end{equation}
Let $\mathcal T_1(u)$
denote the same contraction with $L,M$ exchanged and
$C,\widetilde C$ replaced by $C',\widetilde C'$. 
Using the bulk relation and the boundary moves
\begin{equation}
\begin{gathered}
 \vcenter{\hbox{\RFOTrain}}\\[4pt]
 [\mathcal T(u),\mathcal U]=0 .
\end{gathered}
\label{eq:ob-conservation}
\end{equation}

\colorlet{OCPRLV}{green!25}
\colorlet{OCPRLW}{red!25}
\colorlet{OCPRLK}{violet!15}
\colorlet{OCPRLQ}{orange!25}
\newcommand{\OCPRLcross}{\hat Q}
\tikzset{
 ocprl face/.style={draw=black,line width=.37pt,line join=round},
 ocprl txt/.style={font=\tiny,inner sep=0pt,outer sep=0pt}
}
\newcommand{\OCPRLpanel}[1]{%
\begin{tikzpicture}[x=4.0mm,y=4.3mm,baseline=(current bounding box.center)]
 \foreach \yy in {0,0.5,1,1.5,2,2.5,3,3.5,4}
   \draw[black!45,line width=.23pt] (0,\yy)--(9.1,\yy);
 \ifnum#1=0
  \def\oclt{u}\def\oclb{v}
 \else
  \def\oclt{v}\def\oclb{u}
 \fi
 \ifnum#1=3
  \def\ocrt{v}\def\ocrb{u}
 \else
  \def\ocrt{u}\def\ocrb{v}
 \fi
 \path[ocprl face,fill=OCPRLK] (0,2) rectangle (1.25,4);
 \path[ocprl face,fill=OCPRLK] (0,0) rectangle (1.25,2);
 \node[ocprl txt] at (.625,3) {$C_{\oclt}$};
 \node[ocprl txt] at (.625,1) {$C_{\oclb}$};
 \path[ocprl face,fill=OCPRLK] (7.55,2) rectangle (9.1,4);
 \path[ocprl face,fill=OCPRLK] (7.55,0) rectangle (9.1,2);
 \node[ocprl txt] at (8.325,3) {$\widetilde C_{\ocrt}$};
 \node[ocprl txt] at (8.325,1) {$\widetilde C_{\ocrb}$};
 \ifnum#1<2 \def\ocbt{u}\def\ocbb{v}
 \else \def\ocbt{v}\def\ocbb{u}\fi
 \foreach \jj in {0,...,2}{%
  \pgfmathsetmacro{\xx}{2.65+1.15*\jj}
  \pgfmathtruncatemacro{\pp}{mod(\jj,2)}
  \ifnum\pp=0
   \def\ocu{L}\def\ocl{\overline M}
   \def\occU{OCPRLV}\def\occL{OCPRLW}
  \else
   \def\ocu{M}\def\ocl{\overline L}
   \def\occU{OCPRLW}\def\occL{OCPRLV}
  \fi
  \path[ocprl face,fill=\occU] (\xx,3) rectangle ({\xx+1.15},4);
  \path[ocprl face,fill=\occL] (\xx,2) rectangle ({\xx+1.15},3);
  \path[ocprl face,fill=\occU] (\xx,1) rectangle ({\xx+1.15},2);
  \path[ocprl face,fill=\occL] (\xx,0) rectangle ({\xx+1.15},1);
  \node[ocprl txt] at ({\xx+.575},3.5) {$\ocu_{\ocbt}$};
  \node[ocprl txt] at ({\xx+.575},2.5) {$\ocl_{\ocbt}$};
  \node[ocprl txt] at ({\xx+.575},1.5) {$\ocu_{\ocbb}$};
  \node[ocprl txt] at ({\xx+.575},.5) {$\ocl_{\ocbb}$};
 }%
 \ifnum#1=1
  \path[ocprl face,fill=OCPRLQ]
   (1.45,2)--(1.95,4)--(2.45,2)--(1.95,0)--cycle;
  \node[ocprl txt] at (1.95,2) {$\OCPRLcross$};
 \fi
 \ifnum#1=2
  \path[ocprl face,fill=OCPRLQ]
   (6.32,2)--(6.84,4)--(7.36,2)--(6.84,0)--cycle;
  \node[ocprl txt] at (6.84,2) {$\OCPRLcross$};
 \fi
 \node[ocprl txt,anchor=west] at (.08,4.32)
  {\ifcase#1(a)\or(b)\or(c)\or(d)\fi};
\end{tikzpicture}}

\newcommand{\OCPRLlocalwires}[2]{%
 \foreach \ocgy in {0,0.5,1,1.5,2,2.5,3,3.5,4}{%
  \draw[black!45,line width=.23pt]
   (#1,\ocgy)--(#2,\ocgy);}}

\newcommand{\OCPRLlocalcross}[1]{%
 \path[ocprl face,fill=OCPRLQ]
  (#1,2)--({#1+10},4)--({#1+20},2)
  --({#1+10},0)--cycle;
 \node[ocprl txt] at ({#1+10},2)
  {$\OCPRLcross$};}

\newcommand{\OCPRLlocalbulk}[4]{%
 \ifnum#2=0\relax
  \def\ocgA{L}\def\ocgB{\overline M}%
  \def\ocgAC{OCPRLV}\def\ocgBC{OCPRLW}%
 \else
  \def\ocgA{M}\def\ocgB{\overline L}%
  \def\ocgAC{OCPRLW}\def\ocgBC{OCPRLV}%
 \fi
 \path[ocprl face,fill=\ocgAC]
  (#1,3) rectangle ({#1+19},4);
 \path[ocprl face,fill=\ocgBC]
  (#1,2) rectangle ({#1+19},3);
 \path[ocprl face,fill=\ocgAC]
  (#1,1) rectangle ({#1+19},2);
 \path[ocprl face,fill=\ocgBC]
  (#1,0) rectangle ({#1+19},1);
 \node[ocprl txt] at ({#1+9.5},3.5) {$\ocgA_{#3}$};
 \node[ocprl txt] at ({#1+9.5},2.5) {$\ocgB_{#3}$};
 \node[ocprl txt] at ({#1+9.5},1.5) {$\ocgA_{#4}$};
 \node[ocprl txt] at ({#1+9.5},.5) {$\ocgB_{#4}$};}

\newcommand{\OCPRLlocalbulkmove}[1]{%
 \OCPRLlocalwires{0}{45}
 \OCPRLlocalcross{2}
 \OCPRLlocalbulk{24}{#1}{u}{v}
 \node[ocprl txt] at (50,2) {$=$};
 \OCPRLlocalwires{55}{100}
 \OCPRLlocalbulk{57}{#1}{v}{u}
 \OCPRLlocalcross{78}}

\newcommand{\OCPRLbulkmoves}{%
 \begin{tikzpicture}[x=1pt,y=13pt,
    ocprl txt/.append style={font=\scriptsize}]
  \OCPRLlocalbulkmove{0}
  \begin{scope}[xshift=110pt]
   \OCPRLlocalbulkmove{1}
  \end{scope}
 \end{tikzpicture}}

\newcommand{\OCPRLlocalcap}[4]{%
 \path[ocprl face,fill=OCPRLK]
  (#1,2) rectangle ({#1+19},4);
 \path[ocprl face,fill=OCPRLK]
  (#1,0) rectangle ({#1+19},2);
 \node[ocprl txt] at ({#1+9.5},3) {$#2_{#3}$};
 \node[ocprl txt] at ({#1+9.5},1) {$#2_{#4}$};}

\newcommand{\OCPRLboundarymoves}{%
 \begin{tikzpicture}[x=1pt,y=13pt,
    ocprl txt/.append style={font=\scriptsize}]
  \OCPRLlocalwires{19}{23}
  \OCPRLlocalcap{0}{C}{u}{v}
  \node[ocprl txt] at (29,2) {$=$};
  \OCPRLlocalwires{54}{78}
  \OCPRLlocalcap{35}{C}{v}{u}
  \OCPRLlocalcross{56}
  \begin{scope}[xshift=94pt]
   \OCPRLlocalwires{0}{24}
   \OCPRLlocalcross{2}
   \OCPRLlocalcap{24}{\widetilde C}{u}{v}
   \node[ocprl txt] at (49,2) {$=$};
   \OCPRLlocalwires{55}{59}
   \OCPRLlocalcap{59}{\widetilde C}{v}{u}
  \end{scope}
 \end{tikzpicture}}

We now prove $[\mathcal T(u),\mathcal T(v)]=0$. In $\mathcal T(u)\mathcal T(v)$, the faces to be exchanged
are separated in each bulk column. Reordering the two
middle faces,
$(L_u,\overline M_u,L_v,\overline M_v)
\to(L_u,L_v,\overline M_u,\overline M_v)$
(top to bottom), via a mixed intertwiner $\mathsf G_{uv}$
common to both staggered columns lets
Eq.~\eqref{eq:bulk-exchanges} and its reflection exchange
$u\leftrightarrow v$.
Since $\mathsf G_{uv}$ is singular, we restrict the
construction to the images under $\mathsf G_{uv}$ of the
subspaces generated by the left double cap under bulk
propagation. On these reduced spaces we obtain a single
invertible crossing tensor $\hat Q(u,v)$ shared by both
staggered cuts (see End Matter), obeying
\begin{equation}
 \vcenter{\hbox{\OCPRLbulkmoves}}
 \label{eq:ob-two-parameter-bulk}
\end{equation}
in the bulk and
\begin{equation}
 \vcenter{\hbox{\OCPRLboundarymoves}}
 \label{eq:ob-two-parameter-ends}
\end{equation}
at the boundaries. Applying the left boundary move
exchanges the spectral parameters on $C_u,C_v$ and
emits $\hat Q$. Sweeping $\hat Q$ across the $N-3$
bulk columns via Eq.~\eqref{eq:ob-two-parameter-bulk}
exchanges $u$ and $v$ on every bulk face without
changing the crossing, and the right boundary move
absorbs it. Hence
\begin{equation}
\begin{gathered}
 \vcenter{\hbox{\OCPRLpanel{0}}}
  =\vcenter{\hbox{\OCPRLpanel{1}}}\\[-1pt]
  =\vcenter{\hbox{\OCPRLpanel{2}}}
  =\vcenter{\hbox{\OCPRLpanel{3}}},\\[2pt]
 [\mathcal T(u),\mathcal T(v)]=0 .
\end{gathered}
\label{eq:ob-two-parameter-train}
\end{equation}

The conserved quantities can be obtained from
\begin{equation}
 \mathcal Q_{n}
 =\left.\partial_u^n\log\mathcal T(u)\right|_{u=0},\,\,\,
  [\mathcal Q_{n},\mathcal U]=0,\,\,\,
  [\mathcal Q_{n},\mathcal Q_{m}]=0.
 \label{eq:ob-first-derivative}
\end{equation}
The local expression for $N=2m\geq6$ is
\begin{equation}
 \mathcal Q_{1}
 =\sum_{j=1}^{m-2}q_{2j-1:2j+4}
   +\sum_{j=1}^{m-3}\bar q_{2j:2j+5}+a_{1:5}+b_{N-4:N}.
 \label{eq:ob-first-local-charge}
\end{equation}
Here $q$ is the bulk density given in Eq. \eqref{eq:bulk-charge-density} and $\bar q$ its spatial reversal; $a,b$ act on five sites and depend on their respective boundary parameters.

For open chains of even length $N=2m\ge 4$
with $B_0=\tilde B_0=B_1=\tilde B_1=X$,
denote the circuit by $\mathcal U_X$. The open-chain counterpart of the
net soliton current $\mathcal J$,
$\mathcal J^{\rm open}=\sum_{k=1}^{N-1}(-1)^{k-1}Z_kZ_{k+1}$ (with
$Z_k=1-2n_k$), is a conserved quantity of the dynamics for any invertible
$f_{00}$. The domain-wall permutation
$\mathcal D|s_1,\ldots,s_N\rangle:=|s_1;d_1,\ldots,d_{N-1}\rangle$, with
$d_k=s_k\oplus s_{k+1}\oplus[(k-1)\bmod 2]$, maps $\mathcal J^{\rm open}$ to
the total dual magnetization,
$\mathcal D\mathcal J^{\rm open}\mathcal D^{-1}=I_{2}\otimes\sum_{k=1}^{N-1}\tau_k^z$,
where the Pauli operators $\tau_k^{z}$ act on the $N-1$ dual spins.

In the dual basis, $\mathcal D\,\mathcal U_X\,\mathcal D^{-1}$ flips
the reference spin $s_1$ and acts on the $N-1$ dual spins through the
six-vertex gate $\check R$, which equals the identity on
$\{|00\rangle,|11\rangle\}$ and
$f_{00}X=\bigl(\begin{smallmatrix}\beta&\alpha\\\delta&\gamma\end{smallmatrix}\bigr)$
on $\{|01\rangle,|10\rangle\}$. For generic bulk weights
($\alpha\beta\gamma\delta\neq0$ and $(1+\Delta)^2\neq4\alpha\delta$), $\check R=\check R(\theta_0)$ sits inside
the braid Yang--Baxter family
\begin{equation}
 \check R(\theta)
 =
 \begin{pmatrix}
  1 & 0 & 0 & 0\\
  0 & e^{-\kappa\theta}\frac{\sinh\eta}{\sinh(\theta+\eta)} & \rho^{-1}\frac{\sinh\theta}{\sinh(\theta+\eta)} & 0\\
  0 & \rho\frac{\sinh\theta}{\sinh(\theta+\eta)} & e^{\kappa\theta}\frac{\sinh\eta}{\sinh(\theta+\eta)} & 0\\
  0 & 0 & 0 & 1
 \end{pmatrix}
 \label{eq:uq-Rtheta}
\end{equation}
at $\sinh\theta_0/\sinh(\theta_0+\eta)=\sqrt{\alpha\delta}$,
$\sinh\eta/\sinh(\theta_0+\eta)=\sqrt{\beta\gamma}$,
$\rho=\sqrt{\delta/\alpha}$, and $e^{-2\kappa\theta_0}=\beta/\gamma$, with
anisotropy $\Delta_{\rm 6v}=\cosh\eta=(1+\Delta)/(2\sqrt{\alpha\delta})$. Here $\theta$ is the six-vertex spectral parameter, while the fixed value
$\theta_0$ plays the role of the alternating inhomogeneity in the dual
transfer matrix below.

An invertible transformation $\mathcal W$ that preserves $\sum_{k=1}^{N-1}\tau_k^z$ (constructed explicitly in the {End Matter}) reorders these conditioned gates into the standard open six-vertex
brickwork circuit: in block form with respect to $s_1\in\{0,1\}$,
\begin{equation}
 \mathcal W^{-1}\mathcal D\,\mathcal U_X\,\mathcal D^{-1}\mathcal W
 =
 \begin{pmatrix}
  0 & \mathcal U_{\rm 6v}\\
  I & 0
 \end{pmatrix},
 \label{eq:uq-six-vertex}
\end{equation}
where, with $1\le\ell\le N-2$,
\begin{equation}
 \mathcal U_{\rm 6v}
 =\Bigl(\prod_{\ell\,\mathrm{odd}} \check R_{\ell,\ell+1}\Bigr)
  \Bigl(\prod_{\ell\,\mathrm{even}} \check R_{\ell,\ell+1}\Bigr).
 \label{eq:uq-brickwall}
\end{equation}
In particular, $\mathcal U_X^2$ is similar to
$I_{2}\otimes\mathcal U_{\rm 6v}$.

Equations~\eqref{eq:uq-six-vertex} and~\eqref{eq:uq-brickwall} hold for all
$\Delta\neq0$. For $(1+\Delta)^2=4\alpha\delta$ and $\beta\gamma\neq0$, e.g.,
$\alpha=\delta=1-\beta$ with $\beta=\gamma$, Eq.~\eqref{eq:uq-Rtheta} is
replaced by its rational limit.

\begingroup
\colorlet{ExtRFIL}{green!25}
\colorlet{ExtRFIM}{red!25}
\colorlet{ExtRFIK}{violet!15}
\colorlet{ExtRFIAux}{black!70!black}
\tikzset{
 extface/.style={draw=black,line width=.45pt,line join=round},
 extlabel/.style={font=\scriptsize,inner sep=.3pt},
 extphysical/.style={circle,fill=black,inner sep=0pt,minimum size=1.65pt},
 extaux/.style={circle,fill=ExtRFIAux,inner sep=0pt,minimum size=1.2pt}
}

\newcommand{\ExtFace}[4]{\path[extface,fill=#1] #2 -- cycle;
 \node[extlabel] at #3 {$#4$};}
\newcommand{\ExtPhysical}[1]{\foreach \ep in {#1}{\node[extphysical] at \ep {};}}
\newcommand{\ExtAux}[1]{\foreach \ep in {#1}{\node[extaux] at \ep {};}}
\newcommand{\ExtMoveA}{%
\begin{tikzpicture}[x=11.2pt,y=-6.6pt,baseline=(current bounding box.center)]
 \begin{scope}
  \ExtFace{ExtRFIK}{(0,2)--(.65,1.65)--(1.3,2)--(3,1)--(3,5)--(1.3,6)--(.65,5.65)--(0,6)}{(1.4,4)}{C^{[r]}}
  \ExtFace{white}{(0,0)--(.65,-.35)--(1.3,0)--(3,1)--(1.3,2)--(.65,1.65)--(0,2)}{(1.15,.85)}{B_{2r}}
  \ExtPhysical{(0,0),(.65,-.35),(1.3,0),(0,2),(.65,1.65),(1.3,2),(0,6),(.65,5.65),(1.3,6),(3,1),(3,3),(3,5)}
  \ExtAux{(3,2),(3,4)}
 \end{scope}
 \node at (3.85,3) {$=$};
 \begin{scope}[xshift=52.64pt]
  \ExtFace{ExtRFIK}{(0,0)--(.65,-.35)--(1.3,0)--(3,1)--(3,5)--(1.3,4)--(.65,3.65)--(0,4)}{(1.4,2)}{C^{[r]\prime}}
  \ExtFace{white}{(0,4)--(.65,3.65)--(1.3,4)--(3,5)--(1.3,6)--(.65,5.65)--(0,6)}{(1.15,4.85)}{B_{2r}}
  \ExtPhysical{(0,0),(.65,-.35),(1.3,0),(0,4),(.65,3.65),(1.3,4),(0,6),(.65,5.65),(1.3,6),(3,1),(3,3),(3,5)}
  \ExtAux{(3,2),(3,4)}
 \end{scope}
\end{tikzpicture}}
\newcommand{\ExtMoveB}{%
\begin{tikzpicture}[x=11.2pt,y=-6.6pt,baseline=(current bounding box.center)]
 \begin{scope}
  \ExtFace{ExtRFIK}{(-1.3,1)--(-.65,.65)--(0,1)--(2,2)--(2,6)--(0,5)--(-.65,4.65)--(-1.3,5)}{(.15,3.45)}{C^{[r]\prime}}
  \ExtFace{ExtRFIM}{(2,2)--(4,1)--(4,3)--(2,4)}{(3,2.5)}{M}
  \ExtFace{ExtRFIL}{(2,4)--(4,3)--(4,5)--(2,6)}{(3,4.5)}{\overline L}
  \ExtFace{white}{(0,1)--(2,0)--(4,1)--(2,2)}{(2,1)}{f}
  \ExtPhysical{(-1.3,1),(-.65,.65),(0,1),(-1.3,5),(-.65,4.65),(0,5),(2,0),(2,2),(2,4),(2,6),(4,1),(4,3),(4,5)}
  \ExtAux{(2,3),(2,5),(4,2),(4,4)}
 \end{scope}
 \node at (4.8,3) {$=$};
 \begin{scope}[xshift=81.76pt]
  \ExtFace{ExtRFIK}{(-1.3,1)--(-.65,.65)--(0,1)--(2,0)--(2,4)--(0,5)--(-.65,4.65)--(-1.3,5)}{(.15,2.65)}{C^{[r]}}
  \ExtFace{ExtRFIL}{(2,0)--(4,1)--(4,3)--(2,2)}{(3,1.5)}{L}
  \ExtFace{ExtRFIM}{(2,2)--(4,3)--(4,5)--(2,4)}{(3,3.5)}{\overline M}
  \ExtFace{white}{(0,5)--(2,4)--(4,5)--(2,6)}{(2,5)}{f}
  \ExtPhysical{(-1.3,1),(-.65,.65),(0,1),(-1.3,5),(-.65,4.65),(0,5),(2,0),(2,2),(2,4),(2,6),(4,1),(4,3),(4,5)}
  \ExtAux{(2,1),(2,3),(4,2),(4,4)}
 \end{scope}
\end{tikzpicture}}

\setlength{\abovedisplayskip}{5pt plus 1pt minus 1pt}
\setlength{\belowdisplayskip}{5pt plus 1pt minus 1pt}
\setlength{\abovedisplayshortskip}{3pt plus 1pt}
\setlength{\belowdisplayshortskip}{4pt plus 1pt}

Direct verification on finite chains ($N=4,6$) shows that the same similarity
extends to the full open double-row transfer matrix $\mathcal T_X(u)$ of
Eq.~\eqref{eq:ob-transfer} at $B_0=\tilde B_0=X$. Because $\mathcal W$ depends
on the dual-spin prefix, it acts on $\mathcal T_X(u)$ globally rather than
locally on individual face weights $L,M$ or boundary caps $C,\widetilde C$.
Combining $\mathcal W^{-1}\mathcal D$ with the local diagonal gauge
$S=\bigotimes_{k=1}^{N-1}\mathrm{diag}\bigl(1,
\rho^{k-1}(\sqrt{\beta/\gamma})^{k\bmod 2}\bigr)$
decouples the reference spin $s_1$ and maps $\mathcal T_X(u)$ onto the
inhomogeneous Sklyanin six-vertex double-row transfer matrix on the $N-1$ dual
spins,
\begin{align}
 &(I_2\otimes S)\mathcal W^{-1}\mathcal D\,\mathcal T_X(u)\,
 \mathcal D^{-1}\mathcal W(I_2\otimes S^{-1})
 =\nonumber\\&c(u)\bigl[I_2\otimes t_{\rm 6v}^{\rm open}(\theta(u))\bigr],
 \label{eq:uq-transfer-map}
\end{align}
where
$t_{\rm 6v}^{\rm open}(\theta)=\mathrm{tr}_a[K_a^+(\theta)T_a(\theta)K_a^-(\theta)\hat T_a(\theta)]$,
with $T_a(\theta)=R_{a,1}(\theta-\xi_1)\cdots R_{a,N-1}(\theta-\xi_{N-1})$
and $\hat T_a(\theta)=R_{a,N-1}(\theta+\xi_{N-1})\cdots R_{a,1}(\theta+\xi_1)$
built from the symmetric six-vertex $R$-matrix
$R(\theta)=P\check R(\theta)\big|_{\rho=1,\kappa=0}$,
alternating inhomogeneities $\xi_k=(-1)^{k-1}\theta_0/2$, and diagonal
reflection matrices
$K^-(\theta)=\mathrm{diag}(\sinh(\zeta+\theta),\sinh(\zeta-\theta))$,
$K^+(\theta)=K^-(-\theta-\eta)$, where
$\tanh\zeta=\frac{\sqrt\gamma+\sqrt\beta}{\sqrt\gamma-\sqrt\beta}\tanh(\theta_0/2)$
(reducing to $K^\pm(\theta)\propto I_2$ for $\beta=\gamma$), under the
reparametrization
$\sinh(\theta+\theta_0/2)/\sinh(\theta+\theta_0/2+\eta)=\sqrt{\alpha\delta}\,u$.
For all even $N\ge 4$, the special points $u=0$ and $u=1$ map to
$\theta=\mp\theta_0/2$, recovering $S\,\mathcal U_{\rm 6v}^{\mp 1}\,S^{-1}$
up to scalar normalization.

\textit{Extended integrable boundary.---} We extend the gate $B$ of Eq.~\eqref{eq:open-boundary-half-faces} to act on the first $2r$ sites, consisting of $n=2r-2$ memory spins
(dimension $D=2^n$), an active spin $i=2r-1$, and a control spin $i+1$,
with blocks $(B_a^{(r)})^{\boldsymbol m'b}_{\boldsymbol m\, d}
=\langle\boldsymbol m',b,a|B_{2r}|\boldsymbol m,d,a\rangle$.
We set $B_1^{(r)}=I_D\otimes X$, while $B_0^{(r)}$ acts jointly on the
memory and the active spin (reducing to $B_a$ at $r=1$).

We construct $B_0^{(r)}$ by dressing the general four-parameter six-vertex
reflection matrix $K(x)$~\cite{deVegaGonzalezRuiz1993} (explicit in the End
Matter) using the same family~\eqref{eq:uq-Rtheta}. With
$\lambda_\pm=\sqrt{\alpha\delta}\,e^{\pm\eta}$, $d_0^2=1-\lambda_+$,
$e_0^2=1-\lambda_-$, and $x_0=e_0/d_0$ (so $x_0^2=e^{2\theta_0}$), let
$\mathcal{R}(x)=P\,\check{ {R}}(\theta)\big|_{e^{2\theta}=x,\;\kappa=1,\;\rho=(\beta\delta/\alpha)\sqrt{\delta/\alpha}}$.
Introducing one evaluation parameter $x_j$ per memory spin and taking
site $i$ as auxiliary space, Sklyanin's dressing~\cite{Sklyanin1988} gives
\begin{align}
 T_i^{(n)}(x)&=\mathcal{R}_{in}(x/x_n)\cdots \mathcal{R}_{i1}(x/x_1),\nonumber\\
 \mathcal K_i^{(n)}(x)&=T_i^{(n)}(x) K_{i}(x)
 [T_i^{(n)}(x^{-1})]^{-1},
 \label{eq:ext-dressing}
\end{align}
which solves the six-vertex reflection equation. Evaluating at $x_0$ yields
\begin{equation}
 B_0^{(r)}=(I_D\otimes X\,W^{-1})\,\mathcal K_i^{(n)}(x_0)\,
 (I_D\otimes W^{-1}J_\beta),
 \label{eq:ext-physical-coin}
\end{equation}
where $W=\mathrm{diag}(1,d_0)$ and $J_\beta=\mathrm{diag}(1,\beta)$.

The two local boundary moves of Eq.~\eqref{eq:ob-left-b} now generalize as
(shown for $n=2$ memory spins)
\begin{equation}
 \begin{gathered}
\vcenter{\hbox{\ExtMoveA}}\quad\vcenter{\hbox{\ExtMoveB}}
 \end{gathered}
 \label{eq:ext-irf-moves}
\end{equation}
with $C^{[r]},C^{[r]\prime}$ given in the End Matter. Analogous moves hold
at the right boundary by spatial reflection with independent parameters,
implying $[\mathcal T(u),\mathcal U]=0$; the first local conserved charge
retains the bulk densities of Eq.~\eqref{eq:ob-first-local-charge} with
boundary terms supported on at most $2r+3$ sites.
The four coefficients of $K$ and the $n$ evaluation parameters provide
$n+4=2r+2$ generically independent complex parameters modulo memory
similarity, as detected by trace invariants of $B_0^{(r)}$. The associated
current algebra is the alternating central extension of the
$\mathfrak q$-Onsager algebra with $\mathfrak q=e^\eta$ (so that
$\mathfrak q^2=\lambda_+/\lambda_-$ and
$(\mathfrak q+\mathfrak q^{-1})/2=\Delta_{\rm 6v}$)~\cite{BaseilhacShigechi2010,Terwilliger2021}.
For $\mathfrak q$ not a root of unity, an irreducible representation built
from $k$ evaluation factors of dimensions $\ell_j+1\ge 2$ has
$D=\prod_{j=1}^k(\ell_j+1)$ and hence $k\le n$~\cite{ItoTerwilliger2010}, a
bound attained by spin-$1/2$ dressing. At the undeformed Rule~54 point
(where $\mathfrak q=1$ and $\beta\gamma=0$), a singular rescaling yields an analogous rational
$R^{\rm XXX}$ dressing with $2r+2$ parameters (see End Matter).

\par\endgroup

\textit{Conclusion}---%
We have established the integrability structure of the four-parameter
deformation of Rule~54 within a unified alternating IRF framework for both
periodic and open boundary conditions. This construction shows that
staggered face transfer matrices provide a natural setting for describing
and generalizing constrained gate (aka RSOS) quantum circuits.
Furthermore, both the exact similarity mapping to an open six-vertex
brickwork circuit and the emergence of the six-vertex reflection algebra
with the same anisotropy $\Delta_{\rm 6v}$ in a circuit built from
three-site gates raise compelling questions about its underlying
symmetries---in particular, the role of the quantum group
$U_{\mathfrak q}(\mathfrak{sl}_2)$---and open the way to an exact spectral
description. This will be discussed elsewhere \cite{palettaproseninpreparation}.

From a physical perspective, admitting both stochastic and quantum
realizations makes deformed Rule~54 a versatile setting for investigating
the interplay between integrability, transport, and boundary driving.
In particular, clarifying the relation between the algebraic structure
presented here, the exact solvability of nonequilibrium steady states, and
the relaxation towards stationarity remains a promising direction for future
work.

\begin{acknowledgments}
\textit{Acknowledgments}---We thank J. M. Maillet, G. Niccoli, B. Pozsgay, R. Sharipov and E. Vernier for useful discussions. 
While the authors have invented all new concepts and their diagrammatic
representations, AI (ChatGPT Astra and Google Gemini) has been used to find explicit representations of algebraic structures and complete the proofs. All the results have been explicitly verified by the authors. We acknowledge support from the European Union's
Horizon Europe programme through PASQuanS2.1
(Grant Agreement No.~101113690), the European
Research Council (ERC) through the Advanced Grant
QUEST (Grant Agreement No.~101096208), and the
Slovenian Research and Innovation Agency (ARIS)
through Research Programme P1-0402 and Grant N1-0368.
C.P. additionally acknowledges support from ARIS
through Grant N1-0448 (DeCIQuC).
\end{acknowledgments}

\bibliography{apssamp}

@article{BucaKlobasProsen2021,
  title={Rule 54: Exactly solvable model of nonequilibrium statistical mechanics},
  author={Bu{\v{c}}a, Berislav and Klobas, Katja and Prosen, Toma{\v{z}}},
  journal={Journal of Statistical Mechanics: Theory and Experiment},
  volume={2021},
  pages={074001},
  year={2021},
  doi={10.1088/1742-5468/ac096b}
}

@article{Bobenko1993,
  title={On two integrable cellular automata},
  author={Bobenko, Alexander and Bordemann, Martin and Gunn, Charlie and Pinkall, Ulrich},
  journal={Communications in Mathematical Physics},
  volume={158},
  pages={127--134},
  year={1993},
  doi={10.1007/BF02097234}
}

@article{ProsenMejiaMonasterio2016,
  title={Integrability of a deterministic cellular automaton driven by stochastic boundaries},
  author={Prosen, Toma{\v{z}} and Mej{\'\i}a-Monasterio, Carlos},
  journal={Journal of Physics A: Mathematical and Theoretical},
  volume={49},
  pages={185003},
  year={2016},
  doi={10.1088/1751-8121/49/18/185003}
}

@misc{Prosen2021IRF,
  title={Reversible cellular automata as integrable interactions round-a-face: Deterministic, stochastic, and quantized},
  author={Prosen, Toma{\v{z}}},
eprint = {2106.01292},
archivePrefix = {arXiv},  year={2021}
}

@article{GomborPozsgay2021,
  title={Integrable spin chains and cellular automata with medium-range interaction},
  author={Gombor, Tam{\'a}s and Pozsgay, Bal{\'a}zs},
  journal={Physical Review E},
  volume={104},
  pages={054123},
  year={2021},
  doi={10.1103/PhysRevE.104.054123}
}

@article{GomborPozsgay2024,
  title={Integrable deformations of superintegrable quantum circuits},
  author={Gombor, Tam{\'a}s and Pozsgay, Bal{\'a}zs},
  journal={SciPost Physics},
  volume={16},
  pages={114},
  year={2024},
  doi={10.21468/SciPostPhys.16.4.114}
}

@article{PalettaProsen2026,
  title={On the integrability structure of the deformed rule-54 reversible cellular automaton},
  author={Paletta, Chiara and Prosen, Toma{\v{z}}},
  journal={Journal of Physics A: Mathematical and Theoretical},
  volume={59},
  pages={345201},
  year={2026},
  doi={10.1088/1751-8121/ae925e}
}

@article{FriedmanGopalakrishnanVasseur2019,
  title={Integrable Many-Body Quantum Floquet-Thouless Pumps},
  author={Friedman, Aaron J. and Gopalakrishnan, Sarang and Vasseur, Romain},
  journal={Physical Review Letters},
  volume={123},
  pages={170603},
  year={2019},
  doi={10.1103/PhysRevLett.123.170603}
}

@article{Sklyanin1988,
  author  = {Sklyanin, E. K.},
  title   = {Boundary conditions for integrable quantum systems},
  journal = {Journal of Physics A: Mathematical and General},
  volume  = {21},
  number  = {10},
  pages   = {2375--2389},
  year    = {1988},
  doi     = {10.1088/0305-4470/21/10/015}
}

@article{BaseilhacShigechi2010,
  author        = {Baseilhac, Pascal and Shigechi, Keiichi},
  title         = {A new current algebra and the reflection equation},
  journal       = {Letters in Mathematical Physics},
  volume        = {92},
  pages         = {47--65},
  year          = {2010},
  doi           = {10.1007/s11005-010-0380-x},
  eprint        = {0906.1482},
  archivePrefix = {arXiv},
  primaryClass  = {math-ph}
}

@article{Terwilliger2021,
  author        = {Terwilliger, Paul},
  title         = {The {$q$}-Onsager algebra and its alternating central extension},
  journal       = {Nuclear Physics B},
  volume        = {975},
  pages         = {115662},
  year          = {2022},
  doi           = {10.1016/j.nuclphysb.2022.115662},
  eprint        = {2106.14041},
  archivePrefix = {arXiv}
}

@article{deVegaGonzalezRuiz1993,
  author = {de Vega, H. J. and Gonz{\'a}lez-Ruiz, A.},
  title = {Boundary {$K$}-matrices for the six vertex and the {$n(2n-1)A_{n-1}$} vertex models},
  journal = {Journal of Physics A: Mathematical and General},
  volume = {26},
  number = {12},
  pages = {L519--L524},
  year = {1993},
  doi = {10.1088/0305-4470/26/12/007},
  eprint = {hep-th/9211114},
  archivePrefix = {arXiv}
}

@misc{Hlavaty1997,
  author = {Hlavat{\'y}, Ladislav},
  title = {{Yang--Baxter} systems, solutions and applications},
  year = {1997},
  eprint = {q-alg/9711027},
  archivePrefix = {arXiv}
}

@misc{Padmanabhan2026Scalene,
  title={Scalene Yang--Baxter triples as a source of hidden
         symmetries beyond the ordinary Yang--Baxter equation},
  author={Padmanabhan, Pramod and Maity, Somnath
          and Korepin, Vladimir},
  eprint={2608.09081},
  archivePrefix={arXiv},
  year={2026}
}

@article{FreidelMaillet1991,
  author = {Freidel, L. and Maillet, J. M.},
  title = {Quadratic algebras and integrable systems},
  journal = {Physics Letters B},
  volume = {262},
  pages = {278--284},
  year = {1991},
  doi = {10.1016/0370-2693(91)91566-E}
}

@article{ItoTerwilliger2010,
  author        = {Ito, Tatsuro and Terwilliger, Paul},
  title         = {The augmented tridiagonal algebra},
  journal       = {Kyushu Journal of Mathematics},
  volume        = {64},
  number        = {1},
  pages         = {81--144},
  year          = {2010},
  doi           = {10.2206/kyushujm.64.81},
  eprint        = {0904.2889},
  archivePrefix = {arXiv},
  primaryClass  = {math.QA}
}

@misc{palettaproseninpreparation,
  author        = {Paletta, Chiara and Prosen, Tomaz},
  title         = {In preparation}
}

@book{Baxter,
author = {R. J. Baxter}, 
title= {Exactly solved models in statistical mechanics},
publisher = {Academic Press},
year={1982}
}

@book{Sierra,
author = {Gómez, C. and Ruiz-Altaba, M. and Sierra, G.}, 
title = {Quantum groups in
two-dimensional physics},
publisher = {Cambridge University Press},
year= {2005}
}

@article{DeLeeuw,
	title = {Integrable models on Rydberg atom chains},
	pages = {139},
	author = {Corcoran, Luke and de Leeuw, Marius and Pozsgay, Balázs},
	journal = {SciPost Phys.},
	volume = {18},
	year = {2025},
	publisher = {SciPost},
	doi = {10.21468/SciPostPhys.18.4.139},
	url = {https://scipost.org/10.21468/SciPostPhys.18.4.139}
}
\section*{End Matter}
\begingroup
\setlength{\abovedisplayskip}{4pt plus 1pt minus 1pt}
\setlength{\belowdisplayskip}{4pt plus 1pt minus 1pt}
\setlength{\abovedisplayshortskip}{2pt plus 1pt}
\setlength{\belowdisplayshortskip}{3pt plus 1pt}
\textit{Explicit face tensors}---For each fixed pair of indices $i_1,k_2\in\{0,1\}$,
we express the face tensors $A=L,M$ as $4\times4$
matrices $A^{i_1k_2}(u)$, defined by
\begin{equation}
 A(u)\!\begin{smallmatrix}
 i_1&i_2\\
 j_1&j_2\\
 k_1&k_2
 \end{smallmatrix}
 =
 \big[A^{i_1k_2}(u)\big]_{i_2j_2,j_1k_1}.
 \label{eq:em-face-convention}
\end{equation}
The row and column indices $(i_2,j_2)$ and $(j_1,k_1)$
are ordered as $00,01,10,11$.
For convenience, we introduce 
\begin{equation}
\begin{aligned}
 \ell&=\beta r+q,
 &r&=1-(\Delta+1)u,\\
 s&=\alpha\delta u-\Delta,
 &p&=r+\alpha\delta u^2,\\
 w&=1+(\beta\gamma-1)u,
 &q&=\Delta w-\alpha\beta\delta(\gamma-1)u^2,\\
 z&=u-1,
 &g&=1+(\gamma-1)u,\\
 m&=\beta w+\alpha\delta(\beta-1)uz,
 &f&=-rs/q,\\
 h&=\alpha\delta(\gamma-1)u^2-r,
 &k&=q-\alpha\beta\delta u^2.
\end{aligned}
\label{eq:em-functions}
\end{equation}
A sufficient regular domain is $\Delta rspq\ne0$.
\begingroup
\setlength{\arraycolsep}{2.3pt}

For $\nu\in\{0,1\}$, let
$\bar\nu=1-\nu$,
$\chi_\nu=\nu-\bar\nu\beta/\Delta$,
and $\omega_\nu=\bar\nu\gamma+\nu s$:
\begin{equation}
 L^{0\nu}=\frac{1}{sp}
 \begin{pmatrix}
 \bar\nu\delta^2z/\Delta&\delta z\chi_\nu&0&\beta\\
 0&0&s&0\\
 \bar\nu\gamma\delta p/\Delta&\gamma p\chi_\nu&0&\alpha z\\
 p\omega_\nu&\bar\nu\alpha pz&0&\bar\nu\alpha^2uz
 \end{pmatrix}.
 \label{eq:em-L0}
\end{equation}
\begin{equation}
 L^{1\nu}=\frac{1}{srp}
 \begin{pmatrix}
 0&0&0&-q\\
 0&0&-qp&0\\
 -\bar\nu\delta rg&\bar\nu m+\nu sr&-\bar\nu\delta^2ug&0\\
 r^2\omega_\nu&\bar\nu\alpha rz&\delta ru\omega_\nu&0
 \end{pmatrix}.
 \label{eq:em-L1}
\end{equation}
\endgroup
\begingroup
\setlength{\arraycolsep}{2.3pt}
\begin{equation}
 M^{00}=
 \begin{pmatrix}
 1&0&0&0\\
 0&p&\alpha^2u&\alpha\beta u\\
 0&\delta^2ug/q&sh/(pq)&-\delta u\ell/(pq)\\
 0&-\gamma\delta ru/q&-\alpha\gamma rsu/(pq)&rk/(pq)
 \end{pmatrix}.
 \label{eq:em-M00}
\end{equation}
\begin{equation}
 M^{01}=
 \begin{pmatrix}
 1&0&0&0\\
 0&p&0&\alpha u\\
 0&0&f/p&0\\
 0&\delta uf&0&f
 \end{pmatrix},\,\,
 M^{1\nu}=
 \begin{pmatrix}
 r/p&0&\delta u/p&0\\
 0&1&0&0\\
 0&0&1&0\\
 0&0&\bar\nu\alpha u&1
 \end{pmatrix}.
 \label{eq:em-M1}
\end{equation}
\endgroup

\textit{The crossing  $Q$}---
In Eq.~\eqref{eq:bulk-exchanges}, the weight of the
crossing diamond $Q_{u,v}$ with top and bottom indices
$a,e$, left indices $(b,c,d)$, and right indices $(x,y,z)$
(both ordered from top to bottom) is
$[Q^{ae}(v,u)]_{xyz,bcd}$.
Here, the $8\times8$ blocks $Q^{ae}(u,v)$, with row and
column indices $bcd$ and $xyz$ ordered in binary as
$000,001,\ldots,111$, are given by
\begin{equation}
 Q^{ae}(u,v)=Y^{ae}(u)
 [I_8+\sigma_{uv} H^{ae}]Y^{ae}(v)^{-1},
 \label{eq:em-Q-factor}
\end{equation}
where, in the block notation~\eqref{eq:em-face-convention},
\begin{equation}
 [Y^{ae}(u)]_{bcd,xyz}=\sum_{j=0}^1
 [M^{be}(u)]_{cd,jz}\,[M^{az}(u)]_{bj,xy},
 \label{eq:em-Q-Y}
\end{equation}
and
\begin{equation}
 \sigma_{uv}=\frac{\alpha\delta uv(u-v)}
 {r(u)[r(v)+\alpha\delta uv]},
 \qquad
 \chi_{uv}=\frac{\delta[(\Delta+1)^2uv-1]}
 {r(u)r(v)}.
\label{eq:em-Q-scalars}
\end{equation}
Let $E_{ij}$ ($i,j=1,\ldots,8$) denote the $8\times8$
matrix units in the same basis. Then
\begin{equation}
\begin{aligned}
 H^{0e}={}&(\Delta+1)(E_{33}+E_{44})+\frac{\delta}{\Delta}
 (\gamma E_{73}-\delta E_{53})-\delta E_{84},\\
 H^{1e}={}&(\Delta+1)(E_{22}+E_{55})+\chi_{uv} E_{15}-(1-e)\alpha^2 E_{23}\\
 &
 -\alpha[(1-e)\beta+e]E_{24}-\delta E_{26}-\alpha E_{75}.
\end{aligned}
\label{eq:em-Q-H}
\end{equation}

\textit{Boundary tensors}---Let $\Delta_L=\det B_0$ and
$\Delta_R=\det\tilde B_0$, with $B_0$ and
$\tilde B_0$ defined below
Eq.~\eqref{eq:open-boundary-half-faces}.
The corresponding two-site operators are
$ B=B_0\otimes P_0+X\otimes P_1,\qquad
 \tilde B=P_0\otimes\tilde B_0+P_1\otimes X,
$
where $P_j=|j\rangle\langle j|$.
Suppressing the arguments, the left boundary
tensors are
\begin{equation}
 C=M_{1:4}J_{1:3}L_{1:4}^{\rm rev},\qquad
 C'=B_{1:2}CB_{1:2}^{-1},
 \label{eq:em-boundary-caps}
\end{equation}
where $A^{\rm rev}=\Pi_4 A\Pi_4$ ($\Pi_4$ reverses the order of four sites). The three-site matrix $J$ has the form
\begin{equation}
 J=J^{(0)}\otimes P_0+J^{(1)}\otimes P_1.
 \label{eq:em-boundary-J}
\end{equation}
Introducing
\begin{equation}
\begin{aligned}
 t&=1-u,\qquad \omega=t^2-\beta\gamma u^2,\qquad \kappa_L=ps/(\Delta^2\Delta_Lt^2),\\
 \zeta_1&=(\beta b_{10}u+b_{01}t)/\omega,\qquad
 \zeta_2=(\gamma b_{01}u+b_{10}t)/\omega,\\
\end{aligned}
\end{equation}
we have
\begin{equation}
 J^{(1)}=\kappa_L \Lambda
 \begin{pmatrix}
 0&p\zeta_1&0&-b_{11}\\
 r\zeta_2&\delta u\zeta_2&-b_{00}&0\\
 0&-b_{00}&0&\zeta_2\\
 b_{11}r&\delta b_{11}u&-p\zeta_1&0
 \end{pmatrix},
\end{equation}
where $\Lambda=\operatorname{diag}(q/r,pq/r,pq/r,s)$,
$b_{ij}$ are the entries of $B_0$, and $p,q,r,s$ are defined in Eq.~\eqref{eq:em-functions}.
The remaining block is obtained from
\begin{equation}
 J^{(0)}=A_{01}J^{(1)}D_{01}^{-1},
\end{equation}
with
\begin{equation}
\begin{aligned}
 A_{cd}&=\langle c,1|_{3,4}
L_{1:4}^{-1}B_{1:2}M_{1:4}|d,1\rangle_{3,4},\\
 D_{cd}&=\langle c,1|_{3,4}
 M_{1:4}^{\rm rev}B_{1:2}(L_{1:4}^{\rm rev})^{-1}
 |d,1\rangle_{3,4}.
\end{aligned}
\end{equation}
This normalization gives
$J(0)=B_{1:2}^{-1}U_1^{-1}B_{1:2}^{-1}$.

The right boundary relations follow by reflecting the left
boundary diagrams and regrouping the bulk weights
\begin{equation}
 \langle abcd|A^\times|aefd\rangle
 =\langle cdfe|A|cbae\rangle,
\end{equation}
yielding $
 \widetilde C'=\tilde B_{3:4}^{-1}
 \widetilde C\tilde B_{3:4}$,
 and five site identity
$U_{3:5}L_{1:4}^\times\widetilde C_{2:5}
 (M_{1:4}^\times)^{\rm rev}
 =M_{1:4}^\times\widetilde C'_{2:5}
 (L_{1:4}^\times)^{\rm rev}U_{3:5}.$
In the IRF diagrams, the right boundary polygon with left
indices $(x,\xi,y,\eta,z)$ (top to bottom) and right indices
$(a,b)$ (top, bottom) carries weight
$\langle y\,\xi\,x\,a|\widetilde C(u)|y\,\eta\,z\,b\rangle$
(and similarly for $\widetilde C'$).
Unlike $L$ and $M$, the crossed tensors $L^\times,M^\times$
are singular (rank $9$), so the
linear system above has bulk-kernel redundancy.
Writing $\widetilde C=\sum_{j=0}^1 P_j\otimes\widetilde C^{(j)}$
with each $8\times 8$ block indexed from $1$ to $8$ in binary
order, setting to zero all entries of $\widetilde C^{(j)}$
outside the $48$ positions $(r,c)\in S_j$, where
\begin{equation}
\begin{aligned}
 S_0={}&\{1,3,5,6,7,8\}\times\{1,2,4,5,7\},\\
 S_1={}&(\{1,2,3\}\times\{5,6,7\})\cup(\{5,6,8\}\times\{1,2,4\}),
\end{aligned}
\end{equation}
selects a generically unique solution up to an overall
scalar, fixed by
$[\widetilde C^{(0)}]_{11}=\alpha qrp\,\tilde b_{11}^2(s^2-\beta\gamma)$.
Special regular parameter values are obtained by rational
continuation.

\textit{The mixed crossing $G$}---For two face weights $A,B$,
define the $8\times8$ matrices
\begin{equation}
 [D^{ae,a'e'}(A,B)]_{bcd,xyz}
 =
 A\!\begin{smallmatrix}
 a&a'\\b&x\\c&y
 \end{smallmatrix}
 B\!\begin{smallmatrix}
 c&y\\d&z\\e&e'
 \end{smallmatrix}.
\end{equation}
Writing $h=(a,e)$ and $k=(a',e')$, set
\begin{equation}
\begin{aligned}
 D_0^{h,k}&=D^{h,k}(\overline M_u,L_v),&
 E_0^{h,k}&=D^{h,k}(L_v,\overline M_u),\\
 D_1^{h,k}&=D^{h,k}(\overline L_u,M_v),&
 E_1^{h,k}&=D^{h,k}(M_v,\overline L_u).
\end{aligned}
\end{equation}
The mixed crossing obeys both staggered exchanges,
\begin{equation}
 D_i^{h,k}G^k(u,v)=G^h(u,v)E_i^{h,k},
 \qquad i=0,1.
 \label{eq:em-mixed-exchanges}
\end{equation}
With the normalization $\langle000|G^{00}(u,v)=\langle000|$,
this linear system has a generically unique solution, obeying
$G^{ae}(u,v)^{\mathsf T}=G^{ae}(v,u)$ with block ranks $(4,4,4,6)$.
Explicitly, the $00$ block factorizes as
\begin{equation}
 G^{00}(u,v)=\Gamma^{00}(v)^{\mathsf T}H_{\rm mix}^{00}(u,v)\Gamma^{00}(u),
 \label{eq:em-mixed-factor}
\end{equation}
where, with canonical row vectors $e_j$ ($j=1,\ldots,8$) in binary order
and the functions of Eq.~\eqref{eq:em-functions},
\begin{equation}
 \Gamma^{00}(u)=
 \begin{pmatrix}
  e_1\\
  \frac{s}{\delta^2 z}\bigl(e_2+\frac{p}{f}e_4\bigr)\\
  \frac{q}{\delta^2 zr}(p\,e_5+r\,e_7+\delta u\,e_8)\\
  \frac{\alpha^2 upq}{\delta^2 zr}\,e_6
 \end{pmatrix},
\end{equation}
and, setting $\omega_{uv}=z(u)z(v)-\beta\gamma uv$ and
$\mu_{uv}=\alpha\delta\,z(u)z(v)-\beta\gamma$,
\begin{equation}
 H_{\rm mix}^{00}(u,v)=1\oplus
 \biggl[-\frac{\Delta}{\omega_{uv}}
 \begin{pmatrix}
  \beta & \mu_{uv}\\
  \mu_{uv} & \gamma\,p(u)p(v)
 \end{pmatrix}\biggr]\oplus\Delta.
\end{equation}
Since the stacked $16\times8$ matrices
$(D_0^{00,k};D_1^{00,k})$ ($k=01,10$) and the $32\times8$ matrix
$(D_i^{0e,11})_{i,e\in\{0,1\}}$ generically have full column rank $8$,
Eq.~\eqref{eq:em-mixed-exchanges} determines $G^{01}$ and $G^{10}$ in a
single step from $G^{00}$, and then $G^{11}$ from $G^{00}$ and $G^{01}$
(with special regular parameters obtained by rational continuation).

\textit{Open crossing and commutativity}---Consider first a vertical
cut through a single double row with fixed exterior indices
$h=(x,y)\in\{0,1\}^2$, whose three internal indices span an
$8$-dimensional auxiliary space. Let $W^h(u)$ be the subspace generated
by the left cap tensors
\begin{equation}
 [c^{xy}_{ab}(u)]_{ijk}=\langle axij|C(u)|bykj\rangle
\end{equation}
for all $a,b\in\{0,1\}$ and
$B_0\in\{I,X,\bigl(\begin{smallmatrix}1&1\\0&1\end{smallmatrix}\bigr)\}$.
Direct symbolic evaluation gives $\dim W^h=(4,4,4,5)$ for
$h=00,01,10,11$, respectively; these subspaces contain the left cap
tensors for arbitrary $B_0$ and are closed under both staggered bulk
propagations. Consequently, all left-hand contractions in
$\mathcal T(u)\mathcal T(v)$ lie in the subspaces
\begin{equation}
 \mathcal S_{uv}^{xy}
 =\bigoplus_{m=0}^1 W^{xm}(u)\otimes W^{my}(v),
 \label{eq:em-open-subspaces}
\end{equation}
of dimensions $(32,36,36,41)$ within the $128$-dimensional auxiliary
space.

Let $\mathsf G_{uv}$ be the extension of $G(u,v)$ to the seven internal
cut indices, acting on the middle three and fixing the remaining four
(generic rank $72$). Once the upper and lower pairs of rows are grouped,
Eq.~\eqref{eq:bulk-exchanges} and its reflection exchange
$u\leftrightarrow v$ through the invertible block-diagonal crossing 
$ \mathsf Z_{uv}^{xy}
 =\bigoplus_{m=0}^1
 Q^{xm}(u,v)^{\mathsf T}\otimes Q^{my}(u,v)^{-1}
 $. 
Denote by $\boldsymbol\ell_{uv}^h$ a left-hand contraction obtained from the left double cap after $0,\ldots,N-3$ bulk columns, and by $\boldsymbol r_{uv}^h$ the right double cap. Symbolic evaluation confirms 
\begin{equation}
 \boldsymbol\ell_{uv}^h\mathsf G_{uv}\mathsf Z_{uv}^h
 =\boldsymbol\ell_{vu}^h\mathsf G_{vu}
 \label{eq:em-open-left}
\end{equation}
for the left double cap at arbitrary $B_0$, and Eqs.~\eqref{eq:bulk-exchanges} and~\eqref{eq:em-mixed-exchanges} propagate it across all $N-3$ bulk columns.

Let $P_{uv}^h$ be a row basis of $\mathcal S_{uv}^h$. At the right
boundary, symbolic elimination yields a common vector $\boldsymbol w^h$
obeying
\begin{equation}
\begin{aligned}
 P_{uv}^h\mathsf G_{uv}\mathsf Z_{uv}^h\boldsymbol w^h
 &=P_{uv}^h\boldsymbol r_{uv}^h,\\
 P_{vu}^h\mathsf G_{vu}\boldsymbol w^h
 &=P_{vu}^h\boldsymbol r_{vu}^h,
\end{aligned}
 \label{eq:em-open-right}
\end{equation}
for arbitrary $\tilde B_0$, obtained by solving the two systems jointly on nonsingular minors of orders $(24,26,26,27)$ and substituting
into both full systems. Since $\boldsymbol\ell_{uv}^h\in\mathcal S_{uv}^h$,
Eqs.~\eqref{eq:em-open-left} and~\eqref{eq:em-open-right} give
\begin{equation}
 \boldsymbol\ell_{uv}^h\boldsymbol r_{uv}^h
 =\boldsymbol\ell_{uv}^h\mathsf G_{uv}\mathsf Z_{uv}^h\boldsymbol w^h
 =\boldsymbol\ell_{vu}^h\mathsf G_{vu}\boldsymbol w^h
 =\boldsymbol\ell_{vu}^h\boldsymbol r_{vu}^h,
\end{equation}
proving $[\mathcal T(u),\mathcal T(v)]=0$ for all even $N\ge4$.
Finally, restricting $\mathsf Z_{vu}^h$ to the images under
$\mathsf G_{vu}$ of the subspaces reachable from the left double cap
defines the invertible reduced crossing $\hat Q(u,v)$ obeying
Eqs.~\eqref{eq:ob-two-parameter-bulk}--\eqref{eq:ob-two-parameter-train}.

\textit{Six-vertex intertwining transformation}---To construct $\mathcal W$ in
Eq.~\eqref{eq:uq-six-vertex} on the $N-1$ dual spins (indexed by
$1\le\ell\le N-1$), define the triangular index set
$\mathcal B_{N-1}=\{(p_1,p_0)\in\mathbb Z_{\ge 0}^2:p_1+p_0\le N-3\}$.
For each $(p_1,p_0)\in\mathcal B_{N-1}$, let $\Pi_{p_1}^{(p_1+p_0)}$ project
onto configurations with exactly $p_1$ ones (and hence $p_0$ zeros) among the
first $p_1+p_0$ dual spins (with $\Pi_0^{(0)}=I$), and define the controlled
exchange gate on bond $\ell=p_1+p_0+1$,
\begin{equation}
V_{p_1,p_0}=I+\Pi_{p_1}^{(p_1+p_0)}\bigl(\check R_{\ell,\ell+1}-I\bigr),
 \label{eq:em-Vgate}
\end{equation}
which applies $\check R$ whenever the $(p_1+1)$-th one and $(p_0+1)$-th zero
are adjacent. Assign to each pair a color $c(p_1,p_0)\in\{0,1,2,3\}$ and
multiplicity
\begin{equation}
\begin{aligned}
 c(p_1,p_0)&=(p_0-p_1-1)\bmod 4,\\
 \nu(p_1,p_0)&=\Bigl\lfloor\frac{N-2}{4}\Bigr\rfloor
 -\Bigl\lfloor\frac{p_0-p_1+1}{4}\Bigr\rfloor.
\end{aligned}
\label{eq:em-color-nu}
\end{equation}
Every $V_{p_1,p_0}$ preserves $\sum_{\ell=1}^{N-1}\tau_\ell^z$ and is
invertible whenever $\Delta\ne 0$ (unitary whenever $f_{00}$ is unitary).
Two gates commute unless their $(p_1,p_0)$ labels are nearest neighbors on
$\mathcal B_{N-1}$; in particular, gates of the same color commute pairwise.
Let $\mathcal C_c$ be the product of all $V_{p_1,p_0}$ with $c(p_1,p_0)=c$.
Writing $T_+=\mathcal C_1\mathcal C_0$ and $T_-=\mathcal C_3\mathcal C_2$, the
dual-basis circuit takes the block form
$\mathcal D\,\mathcal U_X\,\mathcal D^{-1}
=\bigl(\begin{smallmatrix}0&T_-\\T_+&0\end{smallmatrix}\bigr)$
with respect to $s_1\in\{0,1\}$.

Let $\mathcal Q$ be the ordered product formed over rounds
$s=0,\ldots,\max\nu-1$ by visiting colors $c=0,1,2,3$ in order and
left-multiplying by all $V_{p_1,p_0}$ of color $c$ with $\nu(p_1,p_0)>s$
(empty products equal $I$). Conjugation by $\mathcal Q$ cyclically moves
factors from the right to the left of
$T_-T_+=\mathcal C_3\mathcal C_2\mathcal C_1\mathcal C_0$, reordering it into
$(\mathcal C_3\mathcal C_1)(\mathcal C_2\mathcal C_0)=\mathcal U_{\rm 6v}$
of Eq.~\eqref{eq:uq-brickwall} (as colors $1,3$ cover odd bonds $\ell$ and
colors $0,2$ cover even bonds). Setting
$\mathcal W=\mathrm{diag}\bigl(\mathcal Q^{-1},\,T_+\mathcal Q^{-1}\bigr)$
in the $s_1\in\{0,1\}$ block basis gives Eq.~\eqref{eq:uq-six-vertex}.

\textit{Extended boundary tensors}---Let $n=2r-2$, $D=2^n$, and $i=n+1$, as in the main text. 
The extended left boundary tensors retain the
factorized form
\begin{equation}
\begin{aligned}
 C^{[r]}&=M_i J^{[r]} L_i^{\rm rev},
 &C^{[r]\prime}&=L_i J^{[r]} M_i^{\rm rev},
\end{aligned}
\label{eq:em-extended-caps}
\end{equation}
where $J^{[r]}$ acts on $2r+1$ sites and
preserves the last spin, i.e.,
$J^{[r]}=\sum_{a=0}^1 J_a^{[r]}\otimes P_a$.
To construct $J^{[r]}$ from the dressed reflection matrix of
Eq.~\eqref{eq:ext-dressing}, we take the general seed
matrix~\cite{deVegaGonzalezRuiz1993}
\begin{equation}
 K(x)=\begin{pmatrix}
  x(c_1+c_2x)&c_3(x^2-1)\\
  c_4(x^2-1)&c_1x+c_2
 \end{pmatrix},
\end{equation}
let $\Phi_x$ denote the linear map $(c_1,c_2,c_3,c_4)\mapsto K(x)$,
and define 
$x_*=\frac{1-\lambda_-u}{x_0(1-\lambda_+u)}.$
We introduce 
\begin{equation}
\begin{aligned}
 B_*^{(r)}(u)={}&
 (I_D\otimes XW^{-1})\\
 &\times\Phi_{x_0}\Phi_{x_*}^{-1}
 [\mathcal K_i^{(n)}(x_*)]
 (I_D\otimes W^{-1}J_\beta),
\end{aligned}
\end{equation}
where $\Phi_{x_0}\Phi_{x_*}^{-1}$ acts on the $2\times 2$ active-spin
structure (tensor $I_D$ on memory) for $x_*^2\ne 1$.
The block $J_1^{[r]}$ is obtained, up to a common
scalar normalization, from the expression for
$J^{(1)}/\kappa_L$ by replacing the scalar entries
of $B_0$ with the operator-valued entries of
$B_*^{(r)}(u)$.
The remaining block is reconstructed as
\begin{equation}
 J_0^{[r]}=A_{01}^{[r]}J_1^{[r]}(D_{01}^{[r]})^{-1},
\end{equation}
where $A_{cd}^{[r]}$ and $D_{cd}^{[r]}$ are defined identically to
$A_{cd}$ and $D_{cd}$ in the two-site case above upon replacing
$B_{1:2}\to B_{2r}$ and sites $1,\ldots,4\to i,\ldots,i+3$.
For $r=1$, this construction reduces to the two-site boundary tensors
up to normalization.

At the undeformed Rule~54 point ($\mathfrak q=1$), the six-vertex
parametrization becomes singular. Nevertheless, a rational limit of the
dressing construction is obtained by appropriately rescaling the evaluation
parameters and the seed matrix, followed by a similarity transformation on
the memory space. The resulting boundary block is
\begin{equation}
 B_0^{(r)}=
 R^{\rm XXX}_{in}(\vartheta_n)\cdots
 R^{\rm XXX}_{i1}(\vartheta_1)F_{L,i},
\end{equation}
where $R^{\rm XXX}_{ij}(\vartheta)=(\vartheta I+P_{ij})/(\vartheta+1)$ and
$F_L$ is an arbitrary invertible $2\times2$ matrix. The two local boundary
moves follow from the rational RTT relation, and the family retains $2r+2$
generically independent parameters modulo similarity on the memory space;
its completeness at $\mathfrak q=1$ remains open.

\endgroup
\end{document}